\documentclass[12pt, a4paper]{article}
\usepackage{amsfonts}
\usepackage{amssymb}
\usepackage{amsmath}
\usepackage{array}
\usepackage{bm}
\usepackage{cancel}
\usepackage{cite}
\usepackage{epsfig}
\usepackage{graphicx}
\usepackage[colorlinks=true,pdfstartview=FitV,linkcolor=blue,citecolor=blue,urlcolor=blue]{hyperref}
\usepackage{latexsym}
\usepackage{multirow}
\usepackage{rotating}
\usepackage{slashed}
\usepackage{verbatim}
\usepackage{xcolor}
\usepackage[export]{adjustbox}
\usepackage[normalem]{ulem}
\usepackage[utf8]{inputenc}
\usepackage{subcaption}
\usepackage{placeins}
\usepackage{amsthm}
\newtheorem{theorem}{Theorem}[section]

\usepackage{CJKutf8}

\numberwithin{equation}{section}

\begin{document}

\begin{titlepage}

\begin{flushright}
\small

KOBE-COSMO-26-18
\\
\end{flushright}
\vspace{.3in}

\begin{center}
{\Large\bfseries Symmetry of Defect-Seeded Bounce}
\vskip 2mm
\bigskip\color{black}
\vspace{1cm}{
{\large
Ryusuke Jinno and Shogo Matake
}}

{\small
\vskip 7mm
Department of Physics, Graduate School of Science, Kobe University, 1-1 Rokkodai, Kobe, Hyogo 657-8501, Japan
}

\bigskip

\begin{abstract}
We prove symmetry properties of bounce solutions describing soliton-seeded vacuum decay.
We show that every bounce possesses $O(3)$ symmetry in the presence of a domain wall and $O(2)$ symmetry in the presence of a global cosmic string.
Our analysis is based on reduced variational problems adapted to the space-dependent boundary conditions associated with the soliton configurations, together with rescaling arguments relating their minimizers to least-action bounce solutions.
These results provide a justification for the symmetry assumptions commonly used in studies of soliton-seeded tunneling.
\end{abstract}

\end{center}
\end{titlepage}

\clearpage

\tableofcontents
%%%%%%%%%%%%%%%%%%%%%%%%%%%%%%%%%%%%%%%%%%%%%%%%%%

%%%%%%%%%%%%%%%%%%%%%%%%%%%%%%%%%%%%%%%%%%%%%%%%%%
\section{Introduction}
%%%%%%%%%%%%%%%%%%%%%%%%%%%%%%%%%%%%%%%%%%%%%%%%%%

Vacuum decay is one of the most interesting nonperturbative phenomena in quantum field theory, in which a metastable state decays through quantum tunneling.
In predicting the cosmological consequences of vacuum decay that may have occurred at various stages in the history of the Universe, a key quantity is the decay rate.
Recently, considerable attention has been attracted to vacuum decay with less symmetry than in the conventional case of a homogeneous false-vacuum configuration (see Refs.~\cite{Steinhardt:1981ec,Steinhardt:1981mm,Jensen:1982jv,Hosotani:1982ii,Witten:1984rs} for earlier work).
A representative example is bubble nucleation in the presence of solitons~\cite{Yajnik:1986tg,Yajnik:1986wq,Dasgupta:1997kn,Kumar:2008jb,Lee:2013zca,Lee:2013ega,Koga:2019mee,Kumar:2009pr,Kumar:2010mv,Agrawal:2022hnf}, in which the spatially biased nucleation rate modifies cosmological observables.\footnote{
Other examples contain overdensities and black holes~\cite{Hiscock:1987hn,Green:2006nv,Gregory:2013hja,Burda:2015yfa,Mukaida:2017bgd,Canko:2017ebb,Dai:2019eei,El-Menoufi:2020ron,Oshita:2018ptr,Balkin:2021zfd,Dai:2021boq,Strumia:2022jil}.}
Solitons also give rise to another tunneling process, namely the vacuum decay of the solitons themselves~\cite{Preskill:1992ck,Monin:2009gi,Dunsky:2021tih,Eto:2022lhu,Chitose:2023dam,Ingoldby:2025wcl,Tranchedone:2026lav,Domcke:2026xza}.
The finite lifetimes of metastable solitons can lead to cosmological scenarios that differ from those involving stable solitons.
Metastable cosmic strings are of particular interest in this context, as partly motivated by observations from pulsar timing arrays (PTAs)~\cite{NANOGrav:2023hvm}.
In both cases, predicting cosmological observables requires determining the decay rate in a spatially dependent background.

The decay rate is determined by the nontrivial solution of the Euclidean equations of motion with the least action, known as the bounce solution~\cite{Coleman:1977py,Callan:1977pt}.
In the absence of solitons, the symmetry properties of bounce solutions have been extensively studied.
For a single scalar field, it was proven that the least-action bounce possesses $O(D)$ symmetry for $D > 2$, where $D$ denotes the dimension of Euclidean spacetime, under broad assumptions on the scalar potential~\cite{Coleman:1977th}.
The proof is based on a reduced variational problem, in which the kinetic term is minimized while the potential term is held fixed, together with a symmetric rearrangement and a scale transformation.
This result was later extended to theories with multiple scalar fields in Ref.~\cite{Blum:2016ipp}, where it was shown that, provided a minimizer of the corresponding reduced problem exists, the least-action bounce is likewise $O(D)$ symmetric for $D > 2$.
More recently, the Coleman--Glaser--Martin analysis for a single scalar field was extended to finite temperature in Ref.~\cite{Shoji:2025nvj}, where the finite-temperature bounce was shown to possess $O(D - 1)$ symmetry.
Symmetry properties of bounce solutions in the presence of gravity have also been studied using the AdS/CFT correspondence~\cite{Oshita:2023pwr}.

In previous studies of soliton-seeded vacuum decay, the bounce has often been assumed to possess $O(3)$ symmetry in the presence of a domain wall~\cite{Blasi:2022woz}, $O(2) \times O(2)$ symmetry in the presence of a cosmic string~\cite{Dasgupta:1997kn,Chatrchyan:2025uar}, and $O(3)$ symmetry in the presence of a monopole~\cite{Agrawal:2022hnf}.
These symmetry assumptions are indeed motivated because the inhomogeneous configuration before the transition breaks the $O(4)$ symmetry of the homogeneous false-vacuum configuration.
Nevertheless, it is nontrivial whether the bounce, in which the soliton itself may also be deformed, necessarily inherits these symmetries.
Unlike in the absence of solitons, these symmetry assumptions have not previously been mathematically justified.

Related symmetry theorems for minimizers have been developed in the mathematical literature.
In particular, the symmetry of $C^1$ minimizers has been proven for broad classes of variational problems, including cylinder-type problems, in which the integrands depend explicitly on some coordinates while the minimizers are symmetric in other directions~\cite{Maris:2009sym}.
These results apply to minimizers of abstract constrained problems and do not by themselves show their relation to least-action bounce solutions with spatially dependent boundary conditions.
In addition, a separate issue arises when the subspace in which we seek symmetry is two-dimensional.
In this case, the constraint takes the form $Q = 0$, where $Q$ is the contribution to the action excluding gradient terms in the symmetric directions.
To our knowledge, there is no general symmetry theorem for minimizers of cylinder-type problems with $Q = 0$.\footnote{
Ref.~\cite{Byeon:2009sym} proves a symmetry theorem with this constraint for two-dimensional non-cylinder-type problems.
}

In this paper, we prove under physically appropriate assumptions that every bounce possesses $O(3)$ symmetry in the presence of a domain wall and $O(2)$ symmetry in the presence of a global cosmic string.
In both cases, we use a reduced variational problem and rescale only the Euclidean coordinates parallel to the soliton.
The basic idea comes from the mathematical work discussed above.
In the domain-wall case, we first formulate a reduced variational problem by separating the Euclidean coordinates parallel to the wall from the coordinate perpendicular to it.
We then relate the minimizers of this problem to the least-action bounce solutions by a rescaling of the coordinates.
Finally, we use a reflection argument to prove the $O(3)$ symmetry.
In the case of a global cosmic string, the scaling properties imply $Q = 0$, leading to a degeneracy in the reduced problem.
To address this difficulty, we make additional assumptions that allow us to extend the argument and prove the $O(2)$ symmetry.

The rest of this paper is organized as follows.
In Sec.~\ref{sec:main_DW}, we formulate the problem of tunneling seeded by a domain wall, state the symmetry theorem, and prove the $O(3)$ symmetry of the bounce using the reduced variational problem.
In Sec.~\ref{sec:main_CS}, we consider tunneling in the presence of a global cosmic string and prove the $O(2)$ symmetry of the bounce, including the additional argument required by the degeneracy of the corresponding reduced problem.
Finally, Sec.~\ref{sec:summary} is devoted to a summary and discussion.

%%%%%%%%%%%%%%%%%%%%%%%%%%%%%%%%%%%%%%%%%%%%%%%%%%
\section{Symmetry of bounce seeded by a domain wall}
\label{sec:main_DW}
%%%%%%%%%%%%%%%%%%%%%%%%%%%%%%%%%%%%%%%%%%%%%%%%%%

In this section, we discuss the symmetry of a bounce seeded by a domain wall.
We first introduce the setup and state the symmetry theorem.
We then prove the theorem using a reduced variational problem and a reflection argument, taking into account the spatially dependent boundary conditions associated with the domain-wall configuration.

%%%%%%%%%%%%%%%%%%%%%%%%%%%%%%%%%%%%%%%%%%%%%%%%%%
\subsection{Setup}
\label{subsec:setup}
%%%%%%%%%%%%%%%%%%%%%%%%%%%%%%%%%%%%%%%%%%%%%%%%%%

We consider a general Euclidean action for multiple scalar fields in four dimensions,
\begin{align}
S_E[\Phi]
&=
\int d^4x \left[ \sum_A \frac{1}{2} (\partial_\mu \Phi_A)^2 +
V(\Phi) \right],
\end{align}
where $\Phi$ collectively denotes the scalar fields $\Phi_A$.
We choose the $z$ direction to be perpendicular to the wall and define
the three Euclidean coordinates parallel to the wall by
\begin{align}
\boldsymbol{x}_{\parallel}
&\equiv
(x_{\parallel,1}, x_{\parallel,2}, x_{\parallel,3})
\equiv
(t, x, y).
\end{align}
The leading component of the decay rate is written as
\begin{align}
\Gamma
&\sim
e^{- B[\Phi_B]}.
\end{align}
Here $\Phi_B$ denotes a bounce solution, while $\Phi_{\mathrm{DW}}(z)$ denotes the domain-wall configuration before the transition (where the subscript DW stands for ``domain wall'').
The action difference relative to the domain-wall background is defined as
\begin{align}
B[\Phi]
&\equiv
\int d^3x_{\parallel} \, dz \left[ \frac{1}{2} \sum_A \left( \sum_{i = 1}^3 (\partial_{x_{\parallel,i}} \Phi_A)^2 + (\partial_z \Phi_A)^2 - (\partial_z \Phi_{A, \mathrm{DW}})^2 \right) + V(\Phi) - V(\Phi_{\mathrm{DW}}) \right].
\end{align}
To describe tunneling from the domain-wall background, we require the bounce configuration to approach the background configuration far from the nucleation region.
We thus impose the following boundary conditions
\begin{align}
\Phi_{A, B}(\boldsymbol{x}_{\parallel}, z)
&\to
\Phi_{A, \mathrm{DW}}(z)
\qquad
(|\boldsymbol{x}_{\parallel}| \to \infty),
\label{eq:BC1}
\\
\Phi_{A, B}(\boldsymbol{x}_{\parallel}, z)
&\to
\Phi_{A, \mathrm{DW}}(z)
\qquad
(z \to \pm \infty).
\label{eq:BC2}
\end{align}

In the following, we refer to the domain-wall configuration $\Phi_{\mathrm{DW}}$ as the background solution.
We refer to any solution with the smallest value of $B[\Phi]$ among all non-background solutions of the Euclidean equations of motion satisfying the boundary conditions above as a bounce.
We consider situations in which at least one bounce solution with a finite action difference $B[\Phi_B]$ exists.
Such a solution need not be unique: there may be a discrete set of bounce solutions with the same action difference, or a continuous family of such solutions.
The proof presented below applies to all of these cases.
The precise assumptions used in our analysis will be stated below.

The proof below relies on a reduced variational problem, whose minimizer is not guaranteed to exist simply from the existence of a bounce solution.
The existence of such a minimizer may depend on the number of negative modes around the bounce, which we do not address in this paper.

%%%%%%%%%%%%%%%%%%%%%%%%%%%%%%%%%%%%%%%%%%%%%%%%%%%
\subsection{Statement of the theorem}
\label{subsec:statement_DW}
%%%%%%%%%%%%%%%%%%%%%%%%%%%%%%%%%%%%%%%%%%%%%%%%%%

We now state the assumptions used in the proof of the main theorem of this section.
\begin{itemize}

\item[\textbf{(A1)}]
There exists a minimizer of the reduced variational problem introduced below for some fixed negative value of the constraint.

\item[\textbf{(A2)}]
Every bounce solution and every minimizer of the reduced variational problem introduced below are of class $C^1$.

\item[\textbf{(A3)}]
For an arbitrary direction in the three-dimensional Euclidean subspace parallel to the domain wall, the functions $Q^t_\pm$ defined below are continuous in $t$.

\end{itemize}
Several comments are in order for these assumptions.
First, assumption~\textbf{(A1)} requires only the existence of a minimizer of the reduced variational problem introduced below.
Neither uniqueness of the minimizer nor discreteness of the set of minimizers is assumed.
Second, the $C^1$ regularity required in assumption~\textbf{(A2)} is expected because both bounce solutions and minimizers satisfy uniformly elliptic equations.
The regularity of solutions to such equations has been extensively studied in the mathematical literature \cite{Mingione:2006reg}, and $C^1$ regularity is known to hold for suitable classes of solutions when the potential $V$ is continuously differentiable\cite{Tolksdorf:1984reg}.
In this paper, we adopt this regularity as an explicit assumption on both bounce solutions and minimizers.
Throughout this section, the Euler--Lagrange equations are understood in the weak sense.\footnote{
A field configuration satisfies the Euler--Lagrange equations in the weak sense if the first variation of the corresponding functional vanishes for every smooth field variation that is zero outside a bounded region.
Such variations preserve the boundary conditions at infinity.
}

Under these assumptions, we state the main theorem of this section.

\begin{theorem}
Every non-background solution of the Euclidean equations of motion
that attains the least value of $B[\Phi]$ is invariant under $O(3)$
transformations in the three-dimensional Euclidean subspace parallel
to the domain wall.
\label{thm:DW_symmetry}
\end{theorem}
In the next subsection, we will introduce the reduced problem to prove the theorem.

%%%%%%%%%%%%%%%%%%%%%%%%%%%%%%%%%%%%%%%%%%%%%%%%%%%
\subsection{Reduced problem}
\label{subsec:reduction_DW}
%%%%%%%%%%%%%%%%%%%%%%%%%%%%%%%%%%%%%%%%%%%%%%%%%%

The proof of Theorem~\ref{thm:DW_symmetry} will be based on a reduced variational problem adapted to the domain-wall boundary conditions, which we introduce in this subsection.
The action difference is decomposed as
\begin{align}
B[\Phi]
&=
K[\Phi] + Q[\Phi],
\end{align}
where
\begin{align}
K[\Phi]
&\equiv
\frac{1}{2} \int d^3x_{\parallel} dz \sum_A \sum_{i = 1}^3 \left( \partial_{x_{\parallel,i}} \Phi_A \right)^2,
\\
Q[\Phi]
&\equiv
\int d^3x_{\parallel} dz \left[ \frac{1}{2} \sum_A \left[ \left( \partial_z \Phi_A \right)^2 - \left( \partial_z \Phi_{A, \mathrm{DW}} \right)^2 \right] +
V(\Phi) - V(\Phi_{\mathrm{DW}}) \right].
\end{align}
Here, $K[\Phi]$ contains the gradient terms in the directions parallel to the domain wall, whereas $Q[\Phi]$ contains the remaining contribution relative to the background domain-wall solution.
This decomposition is based on the behavior under a rescaling of the $\boldsymbol{x}_{\parallel}$ coordinates.
Under the rescaling $\Phi^\sigma(\boldsymbol{x}_{\parallel}, z) = \bar{\Phi}(\boldsymbol{x}_{\parallel}/\sigma, z) = \bar{\Phi}(\boldsymbol{x}_{\parallel}', z)$, the functionals $K$ and $Q$ transform according to
\begin{align}
K[\Phi^\sigma]
&=
\sigma K[\bar{\Phi}],
\label{eq:scale_law_DW1}
\\
Q[\Phi^\sigma]
&=
\sigma^3 Q[\bar{\Phi}].
\label{eq:scale_law_DW2}
\end{align}
For a bounce solution $\Phi_B$, a rescaling in the $\boldsymbol{x}_{\parallel}$ directions gives the Derrick relation $K[\Phi_B] + 3Q[\Phi_B] = 0$~\cite{Derrick:1964ww}.
Since $\Phi_B$ is a non-background solution and is of class $C^1$ by assumption~\textbf{(A2)}, $K[\Phi_B] > 0$ and hence $Q[\Phi_B] < 0$.

To formulate the reduced variational problem, we consider only continuous field configurations that satisfy the boundary conditions~\eqref{eq:BC1} and~\eqref{eq:BC2} with both $K[\Phi]$ and $Q[\Phi]$ finite.
The reduced variational problem is then defined as
\begin{align}
\text{Minimize~}
K[\Phi]
\text{~subject~to~}
Q[\Phi]
&=
Q_0
<
0.
\label{eq:reduced_DW}
\end{align}
A solution of this problem is referred to as a minimizer.
The existence of a minimizer is assumed in assumption~\textbf{(A1)}.
As a necessary condition, a minimizer satisfies
\begin{align}
\delta \left( K[\Phi] + \lambda^2 \left( Q[\Phi] - Q_0 \right) \right)
&=
0,
\label{eq:sta_RP}
\end{align}
where $\lambda^2$ is a Lagrange multiplier.
Equivalently, a minimizer $\Phi_M$ satisfies
\begin{align}
- \nabla_{\parallel}^2 \Phi_{A, M} + \lambda^2 \left( - \partial_z^2 \Phi_{A, M} + \left. \frac{\partial V}{\partial \Phi_A} \right|_{\Phi_M} \right)
&=
0.
\label{eq:eom_minimizer_DW}
\end{align}
Considering the variation corresponding to a scaling of the $\boldsymbol{x}_{\parallel}$ coordinates yields the Derrick relation for the minimizer
\begin{align}
K[\Phi_M] + 3 \lambda^2 Q[\Phi_M]
&=
0.
\end{align}
Since $K[\Phi_M] > 0$ and $Q[\Phi_M] = Q_0 < 0$, this relation implies $\lambda^2 > 0$.
We therefore take $\lambda > 0$.

For later use, it is helpful to introduce the following scale-invariant functional
\begin{align}
R[\Phi]
&=
\frac{K[\Phi]^3}{- Q[\Phi]}.
\end{align}
For a fixed negative value of $Q$, minimizing $R[\Phi]$ is equivalent to minimizing $K[\Phi]$.
Moreover, any configuration with $Q[\Phi] < 0$ can be rescaled in the $\boldsymbol{x}_{\parallel}$ directions to a configuration with $Q[\Phi] = Q_0$, since $Q[\Phi]$ changes by an overall factor $\sigma^3$ under the rescaling (\ref{eq:scale_law_DW1}) and (\ref{eq:scale_law_DW2}).
Note that such a rescaling does not change $R[\Phi]$.
Therefore, minimizing $R[\Phi]$ over all configurations with $Q[\Phi] < 0$ is equivalent to minimizing $K[\Phi]$ subject to the fixed constraint $Q[\Phi] = Q_0 < 0$ up to a rescaling in the $\boldsymbol{x}_{\parallel}$ directions.

%%%%%%%%%%%%%%%%%%%%%%%%%%%%%%%%%%%%%%%%%%%%%%%%%%%
\subsection{Proof}
\label{subsec:symmetry_DW}
%%%%%%%%%%%%%%%%%%%%%%%%%%%%%%%%%%%%%%%%%%%%%%%%%%

In this subsection, we prove Theorem~\ref{thm:DW_symmetry} using the reduced problem introduced in the previous subsection.
The proof consists of three main steps.
First, we show the relation between a bounce solution and a minimizer of the reduced problem.
Second, we prove that every direction admits a unique $Q$-bisecting plane for minimizers of $R[\Phi]$, on which the normal derivative vanishes.
Such configurations include the bounce and configurations obtained from it by appropriate reflections that leave the value of $R$ unchanged.
Finally, we apply a reflection argument to show that the bounce is $O(3)$ symmetric.

%%%%%%%%%%%%%%%%%%%%%%%%%%%%%%%%%%%%%%%%%%%%%%%%%%
\subsubsection*{Step 1: Relation between the reduced problem and the bounce}
%%%%%%%%%%%%%%%%%%%%%%%%%%%%%%%%%%%%%%%%%%%%%%%%%%

We first show that a minimizer of the reduced problem becomes a bounce after an appropriate rescaling in the $\boldsymbol{x}_{\parallel}$
directions.
Let $Q_0 < 0$ be arbitrary.
By the scaling argument given above, a minimizer exists for this value of the constraint.
We denote it by $\Phi_M$, so that $Q[\Phi_M] = Q_0$.
We introduce $\boldsymbol{x}_{\parallel}' \equiv \boldsymbol{x}_{\parallel}/\lambda$ and define
\begin{align}
\widetilde{\Phi}(\boldsymbol{x}_{\parallel}, z)
&=
\Phi_M(\boldsymbol{x}_{\parallel}/\lambda, z)
=
\Phi_M(\boldsymbol{x}_{\parallel}', z).
\end{align}
The rescaled configuration satisfies the Euclidean equations of motion since
\begin{align}
- \nabla_{\parallel}^2 \widetilde{\Phi}_A - \partial_z^2 \widetilde{\Phi}_A + \left. \frac{\partial V}{\partial \Phi_A} \right|_{\widetilde{\Phi}}
&=
\frac{1}{\lambda^2} \left[ - \nabla_{\boldsymbol{x}_{\parallel}'}^2 \Phi_{A, M} + \lambda^2 \left( - \partial_z^2 \Phi_{A, M} + \left. \frac{\partial V}{\partial \Phi_A} \right|_{\Phi_M} \right) \right]
=
0,
\end{align}
where the last equality follows from Eq.~(\ref{eq:eom_minimizer_DW}).
Thus, $\widetilde{\Phi}$ is a solution of the Euclidean equations of motion.
Note that the rescaling preserves the boundary conditions.
Moreover,
\begin{align}
Q[\widetilde{\Phi}]
&=
\lambda^3 Q[\Phi_M]
<
0,
\end{align}
whereas $Q[\Phi_{\mathrm{DW}}] = 0$, and hence $\widetilde{\Phi}$ is a non-background solution.
Its Derrick relation is
\begin{align}
K[\widetilde{\Phi}] + 3Q[\widetilde{\Phi}]
&=
\lambda \left( K[\Phi_M] + 3 \lambda^2 Q[\Phi_M] \right)
=
0.
\end{align}

To complete this first step, it remains to show that $\widetilde{\Phi}$ has the smallest value of $B$ among the non-background solutions of the equations of motion.
This can be seen as follows.

Let $\Phi_{\mathrm{sol}}$ be an arbitrary non-background solution of the equations of motion.
Its Derrick relation gives $Q[\Phi_{\mathrm{sol}}] < 0$.
Since $\Phi_M$ minimizes $R[\Phi]$ over all continuous configurations with $Q[\Phi] < 0$, and since $\widetilde{\Phi}$ is obtained from $\Phi_M$ by a rescaling that leaves $R[\Phi]$ unchanged, we have
\begin{align}
R[\widetilde{\Phi}]
&=
R[\Phi_M]
\leq
R[\Phi_{\mathrm{sol}}].
\end{align}
For any non-background solution of the equations of motion, the Derrick relation implies
\begin{align}
Q[\Phi]
&=
- \frac{1}{3} K[\Phi],
\qquad
B[\Phi]
=
\frac{2}{3} K[\Phi]
>
0.
\end{align}
Consequently, on such solutions,
\begin{align}
R[\Phi]
&=
\frac{K[\Phi]^3}{- Q[\Phi]}
=
3K[\Phi]^2
=
\frac{27}{4} B[\Phi]^2.
\label{eq:R}
\end{align}
Applying this relation to $\widetilde{\Phi}$ and $\Phi_{\mathrm{sol}}$,
we obtain
\begin{align}
B[\widetilde{\Phi}]
&\leq
B[\Phi_{\mathrm{sol}}].
\end{align}
Since $\Phi_{\mathrm{sol}}$ was arbitrary, $\widetilde{\Phi}$ has the lowest value of $B$ among the non-background solutions of the equations of motion and is therefore a bounce $\Phi_B$.

Conversely, every bounce is also a minimizer of $R[\Phi]$, since all bounces have the same $B[\Phi]$ and hence, by Eq.~(\ref{eq:R}), the same value of $R[\Phi]$ as $\widetilde{\Phi}$.
As the preceding argument shows, for each fixed $Q_0 < 0$, rescaling the $\boldsymbol{x}_{\parallel}$ coordinates gives a one-to-one correspondence between the minimizers of the reduced problem and the bounce solutions.

%%%%%%%%%%%%%%%%%%%%%%%%%%%%%%%%%%%%%%%%%%%%%%%%%%
\subsubsection*{Step 2: Existence and uniqueness of $Q$-bisecting planes}
%%%%%%%%%%%%%%%%%%%%%%%%%%%%%%%%%%%%%%%%%%%%%%%%%%

We next consider an arbitrary minimizer $\Phi_M$ among configurations with $Q[\Phi] < 0$.
As shown in Step~1, every bounce is included in this class.
We first study the $t$ direction.
We prove the existence of a $Q$-bisecting plane orthogonal to this direction in the three-dimensional $\boldsymbol{x}_{\parallel}$ subspace.
Here and below, a plane refers to a plane in the $\boldsymbol{x}_{\parallel}$ subspace.
In the full four-dimensional Euclidean space, it corresponds to a three-dimensional hyperplane extending along the $z$ direction and the two remaining $\boldsymbol{x}_{\parallel}$ directions, while the field configuration may retain nontrivial $z$ dependence.
We then show that the normal derivative of $\Phi_M$ vanishes on the plane that divides $Q[\Phi_M]$ into two equal contributions, and that this plane is unique among planes orthogonal to the $t$ direction.
For this minimizer, we define the following quantities by integrating over the remaining coordinates $x$, $y$, and $z$ at fixed Euclidean time $t$
\begin{align}
K(t)
&\equiv
\frac{1}{2} \int dx dy dz \sum_A \sum_{i = 1}^3 \left( \partial_{x_{\parallel,i}} \Phi_{A, M} \right)^2,
\\
Q(t)
&\equiv
\int dx dy dz \left[ \frac{1}{2} \sum_A \left[ \left( \partial_z \Phi_{A, M} \right)^2 - \left( \partial_z \Phi_{A, \mathrm{DW}} \right)^2 \right] + V(\Phi_M) - V(\Phi_{\mathrm{DW}}) \right].
\end{align}
Using these, $K$ and $Q$ can be split into
\begin{align}
K^t_+
&=
\int^\infty _t d\tau K(\tau),
\qquad
K^t_-
=
\int^t _{-\infty} d\tau K(\tau),
\\
Q^t_+
&=
\int^\infty _t d\tau Q(\tau),
\qquad
Q^t_-
=
\int^t _{-\infty} d\tau Q(\tau),
\end{align}
so that $K[\Phi_M] = K^t_+ + K^t_-$ and $Q[\Phi_M] = Q^t_+ + Q^t_-$ for any $t$.

%%%%%%%%%%
\begin{figure}[t!]
\centering
\begin{subfigure}[b]{0.32\textwidth}
\centering
\includegraphics[width=\textwidth]{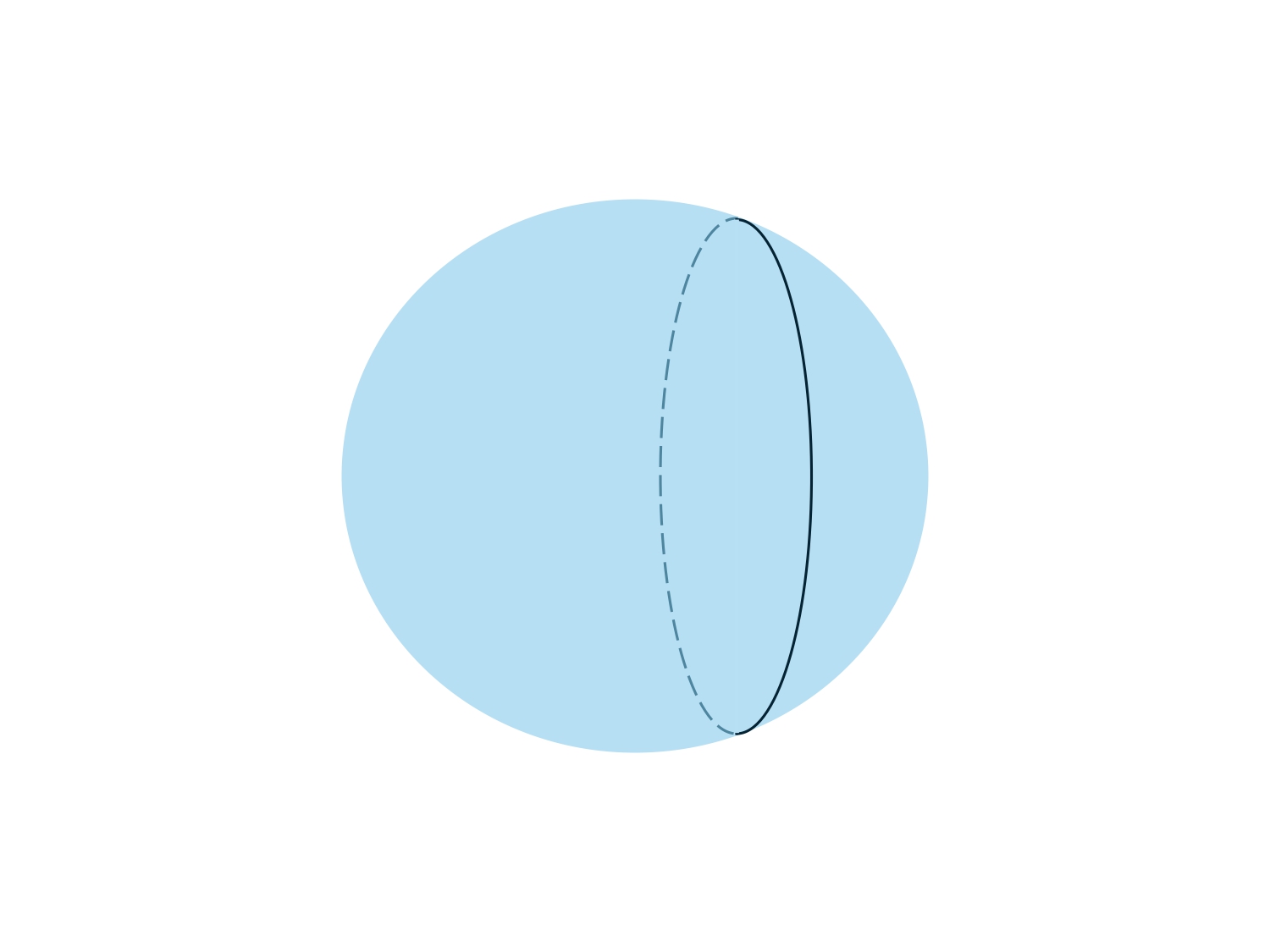}
\caption{Original $\Phi_M$}
\label{fig:reflection1}
\end{subfigure}
\hfill
\begin{subfigure}[b]{0.32\textwidth}
\centering
\includegraphics[width=\textwidth]{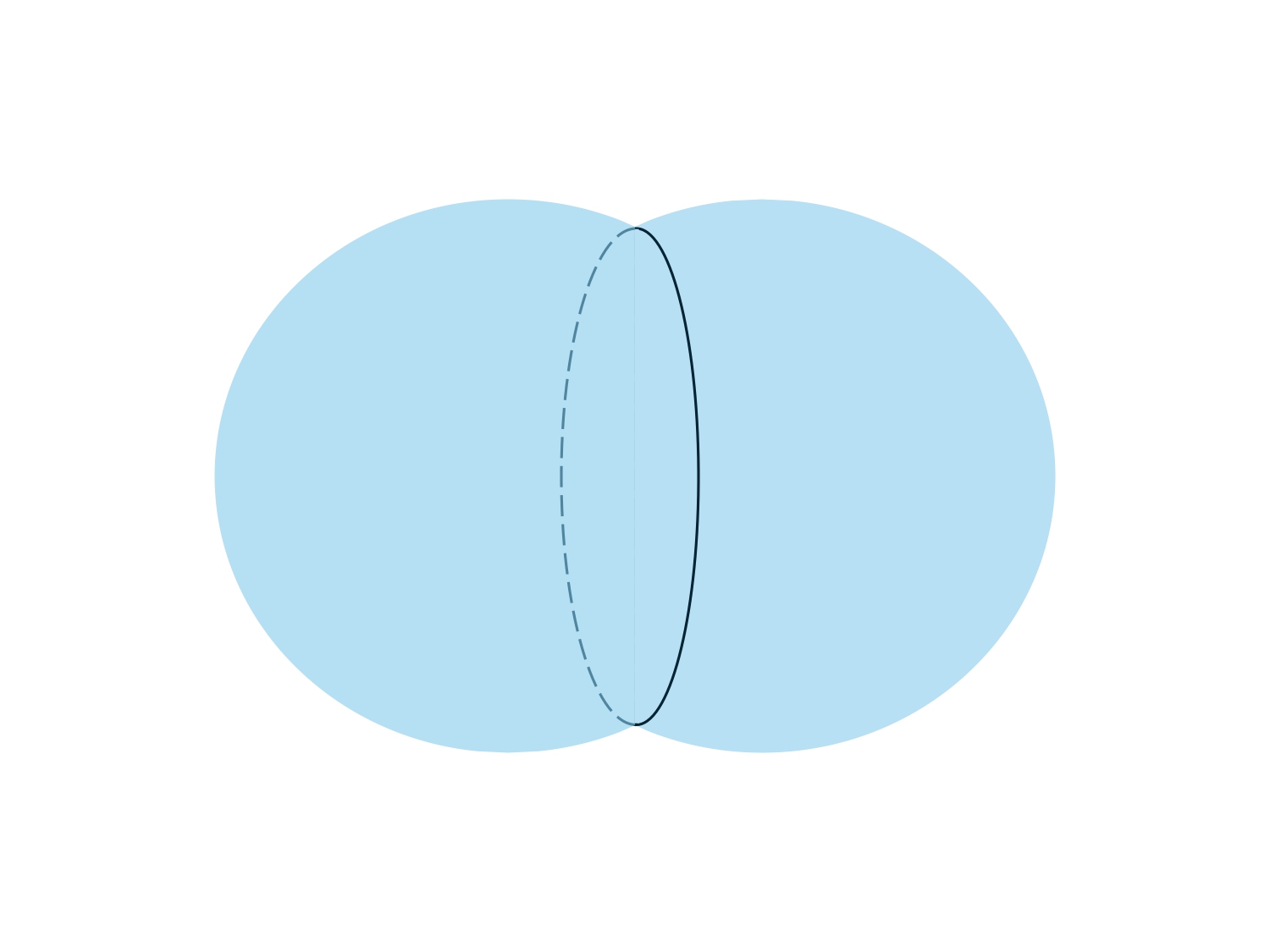}
\caption{Reflected $\Phi_-^{t'}$}
\label{fig:reflection2}
\end{subfigure}
\hfill
\begin{subfigure}[b]{0.32\textwidth}
\centering
\includegraphics[width=\textwidth]{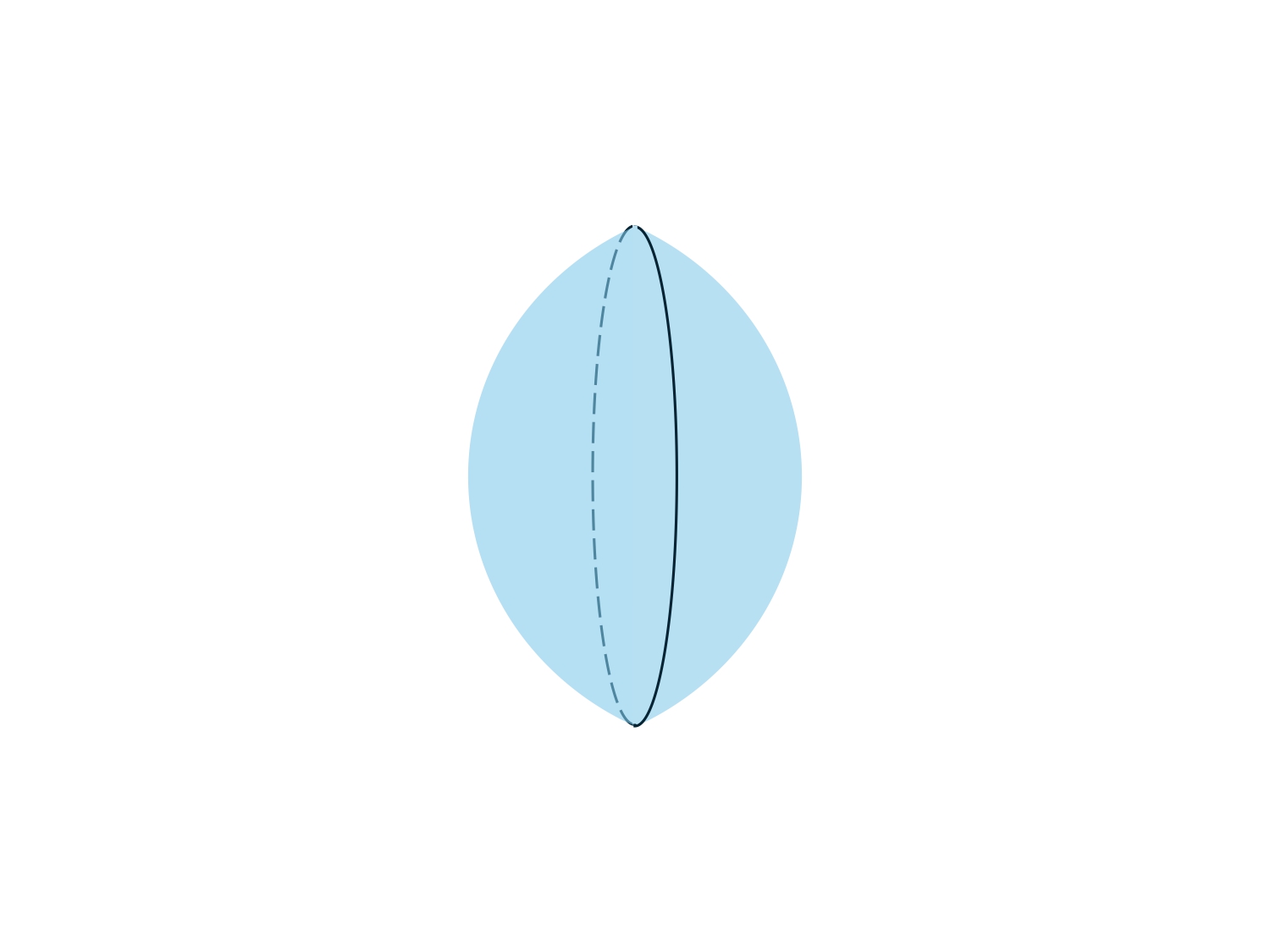}
\caption{Reflected $\Phi_+^{t'}$}
\label{fig:reflection3}
\end{subfigure}
\caption{
Schematic illustration of the reflection construction about the plane $t = t'$.
The configurations $\Phi_-^{t'}$ and $\Phi_+^{t'}$ are obtained by reflecting the smaller-$t$ and larger-$t$ sides of the original configuration $\Phi_M$, respectively.
}
\label{fig:reflection}
\end{figure}
%%%%%%%%%%

Consider the configurations obtained by reflecting $\Phi_M$ about the plane $t = t'$ (see Fig.~\ref{fig:reflection})
\begin{align}
\Phi^{t'}_+
&=
\Phi_M(t' + |t - t'|, x, y, z),
\\
\Phi^{t'}_-
&=
\Phi_M(t' - |t - t'|, x, y, z),
\end{align}
in which we use the configurations on the larger-$t$ and smaller-$t$ sides, respectively.
For these configurations,
\begin{align}
K[\Phi^{t'}_\pm]
&=
2K^{t'}_\pm,
\label{eq:surface1}
\\
Q[\Phi^{t'}_\pm]
&=
2Q^{t'}_\pm.
\label{eq:surface2}
\end{align}
The limits of $Q^t_+$ as $t \to \pm \infty$ are given by
\begin{align}
Q^{-\infty}_+
&=
Q[\Phi_M],
\qquad
Q^\infty_+
=
0.
\label{eq:surface3}
\end{align}
From assumption~\textbf{(A3)}, there must be $t^*$ at which the following relation holds
\begin{align}
Q^{t^*}_\pm
&=
\frac{Q[\Phi_M]}{2}.
\label{eq:surface4}
\end{align}
Furthermore, since $\Phi_M$ minimizes $R[\Phi]$, we have
\begin{align}
R[\Phi_M]
&\leq
R[\Phi^{t^*}_\pm]
\longrightarrow
\frac{K[\Phi_M]}{2}
\leq
K^{t^*}_\pm.
\end{align}
Combining these inequalities with $K^{t^*}_+ + K^{t^*}_- = K[\Phi_M]$, we obtain
\begin{align}
K^{t^*}_+
&=
K^{t^*}_-
=
\frac{K[\Phi_M]}{2}.
\label{eq:surface5}
\end{align}
For notational simplicity, we shift the coordinate so that $t^* = 0$.
For the two configurations obtained by reflecting the original minimizer about the $Q$-bisecting plane $t = 0$,
Eqs.~(\ref{eq:surface1}), (\ref{eq:surface2}), (\ref{eq:surface4}), and (\ref{eq:surface5}) give
\begin{align}
K[\Phi_\pm^0]
&=
2 K_\pm^0
=
K[\Phi_M],
\qquad
Q[\Phi_\pm^0]
=
2 Q_\pm^0
=
Q[\Phi_M].
\label{eq:surface6}
\end{align}
Since both $\Phi_+^0$ and $\Phi_-^0$ have the same values of $K$ and $Q$ as the original minimizer $\Phi_M$, they are also minimizers of the same reduced problem.
By assumption~\textbf{(A2)}, every minimizer is of class $C^1$.
Thus, $\Phi_+^0$ and $\Phi_-^0$ have $C^1$ regularity.

In particular, $\Phi_+^0$ is a $C^1$ configuration satisfying
\begin{align}
\Phi_+^0(t, x, y, z)
&=
\Phi_+^0(- t, x, y, z).
\end{align}
Differentiating this relation with respect to $t$ and evaluating it at $t = 0$, we obtain
\begin{align}
\left. \partial_t \Phi_+^0 \right|_{t = 0}
&=
0.
\end{align}
Since $\Phi_+^0 = \Phi_M$ in the region $t > 0$ and both configurations are of class $C^1$, it follows that
\begin{align}
\left. \partial_t \Phi_M \right|_{t = 0}
&=
\lim_{t\to 0^+} \partial_t \Phi_M
=
\lim_{t\to 0^+} \partial_t \Phi_+^0
=
\left. \partial_t \Phi_+^0 \right|_{t = 0}
=
0.
\label{eq:derivative_Q_DW}
\end{align}
Hence, the derivative of $\Phi_M$ with respect to $t$ vanishes on the $Q$-bisecting plane $t = 0$.
The same argument applies to any minimizer of $R$.

We have thus proven the existence of a $Q$-bisecting plane orthogonal to the $t$ direction, where the normal derivatives of all field components vanish by Eq.~(\ref{eq:derivative_Q_DW}).
In the following, we refer to such a plane as a turning plane.

We next prove that this $Q$-bisecting plane is unique.
We use a proof by contradiction.
Suppose that a second $Q$-bisecting plane exists at $t = t_1 \neq 0$.
We may take $t_1 > 0$ without loss of generality.
The bisection condition is
\begin{align}
Q_+^{t_1}
&=
Q_-^{t_1}
=
\frac{Q[\Phi_M]}{2}.
\end{align}
Applying the argument leading to Eq.~(\ref{eq:surface5}) to this plane gives
\begin{align}
K_+^{t_1}
&=
K_-^{t_1}
=
\frac{K[\Phi_M]}{2}.
\end{align}
The original plane at $t = 0$ also satisfies $K_+^0 = K[\Phi_M]/2$.
We therefore obtain
\begin{align}
0
&=
K_+^0 - K_+^{t_1}
=
\int_0^{t_1} dt \, K(t).
\label{eq:Kint}
\end{align}
Since $K(t)$ is non-negative, Eq.~(\ref{eq:Kint}) implies that $K(t) = 0$ for almost every $t$ in the interval $0 < t < t_1$, meaning that all derivatives of $\Phi_M$ with respect to $t$, $x$, and $y$ vanish almost everywhere in this region.
These derivatives are continuous because $\Phi_M$ is of class $C^1$, and hence they vanish throughout the entire region.
The boundary conditions in the $x$ and $y$ directions then imply
\begin{align}
\Phi_M(t, x, y, z)
&=
\Phi_{\mathrm{DW}}(z),
\end{align}
in the region $0 < t < t_1$.

The equality above and the $C^1$ regularity of $\Phi_M$ imply that $\Phi_M$ and $\Phi_{\mathrm{DW}}$ have the same values and first derivatives at $t = t_1$.
Replacing $\Phi_M$ with $\Phi_{\mathrm{DW}}$ in the region $t < t_1$ therefore preserves the $C^1$ regularity and the required boundary conditions.
We can define the resulting admissible configuration $\Phi'$ as
\begin{align}
\Phi'
&=
\Phi_{\mathrm{DW}} + \theta(t - t_1) \left[ \Phi_M - \Phi_{\mathrm{DW}} \right].
\end{align}
The region $t < t_1$ gives no contribution to either $K[\Phi']$ or $Q[\Phi']$.
The bisection relations therefore give
\begin{align}
K[\Phi']
&=
K_+^{t_1}
=
\frac{K[\Phi_M]}{2},
\qquad
Q[\Phi']
=
Q_+^{t_1}
=
\frac{Q[\Phi_M]}{2},
\end{align}
and hence
\begin{align}
R[\Phi']
&=
\frac{1}{4} R[\Phi_M]
<
R[\Phi_M].
\end{align}
The inequality is strict because $R[\Phi_M] > 0$.
This contradicts the minimality of $\Phi_M$.
Therefore, the $Q$-bisecting plane orthogonal to the $t$ direction is unique.

The same argument applies to every direction in the three-dimensional $(t, x, y)$ subspace.
It follows that each direction admits a unique $Q$-bisecting plane orthogonal to it.
The $C^1$ argument above shows that this plane is also a turning plane.

%%%%%%%%%%%%%%%%%%%%%%%%%%%%%%%%%%%%%%%%%%%%%%%%%%
\subsubsection*{Step 3: Reflection argument for the $O(3)$ symmetry of the bounce}
%%%%%%%%%%%%%%%%%%%%%%%%%%%%%%%%%%%%%%%%%%%%%%%%%%

To prove the $O(3)$ symmetry of the bounce, we start with an arbitrary bounce configuration $\Phi_B$.
We first reflect $\Phi_B$ across its unique $Q$-bisecting plane orthogonal to the $x$ direction and denote the resulting configuration by $\Phi^{(1)}$.
We then apply the same procedure to $\Phi^{(1)}$ in the $y$ direction to obtain $\Phi^{(2)}$, and finally to $\Phi^{(2)}$ in the $t$ direction to obtain $\Phi^{(3)}$.
Without loss of generality, we choose the origins of the coordinates so that these reflection planes are given by $x = 0$, $y = 0$, and $t = 0$, respectively.
At each step, either side of the $Q$-bisecting plane may be reflected onto the other side, and the resulting configurations remain minimizers of $R$ since each reflection preserves the values of $K$ and $Q$.
The uniqueness of the $Q$-bisecting plane proven in Step 2 therefore also applies to these configurations.

We now prove by contradiction that every $Q$-bisecting plane of $\Phi^{(3)}$ passes through the origin.
Let $\mathcal{I}$ denote the reflection through the origin, defined by $\mathcal{I}(\boldsymbol{x}_{\parallel}) = - \boldsymbol{x}_{\parallel}$.
Equivalently, $\mathcal{I}$ is obtained by successive reflections about the planes $t = 0$, $x = 0$, and $y = 0$.
The configuration $\Phi^{(3)}$ is invariant under each of these reflections and is therefore invariant under $\mathcal{I}$.

Suppose that the $Q$-bisecting plane orthogonal to $\hat{n}$ does not pass through the origin.
We may write this plane as $\Pi_{\hat{n}, a}$ with $a > 0$ without losing generality.
We divide the $(t, x, y)$ space into three regions.
Region 1 is defined by $\hat{n} \cdot \boldsymbol{x}_{\parallel} < - a$, region 2 by $- a < \hat{n} \cdot \boldsymbol{x}_{\parallel} < a$, and region 3 by $\hat{n} \cdot \boldsymbol{x}_{\parallel} > a$.
Let $Q_1$, $Q_2$, and $Q_3$ denote their contributions to $Q[\Phi^{(3)}]$, respectively.
Since $\Pi_{\hat{n}, a}$ is a $Q$-bisecting plane, we have
\begin{align}
Q_1 + Q_2
&=
Q_3
=
\frac{Q[\Phi^{(3)}]}{2}.
\end{align}
The reflection $\mathcal{I}$ exchanges regions 1 and 3 and maps region 2 to itself.
The invariance of $\Phi^{(3)}$ under $\mathcal{I}$ therefore gives
\begin{align}
Q_1
&=
Q_3.
\end{align}
These two relations imply
\begin{align}
Q_2 + Q_3
&=
Q_1
=
\frac{Q[\Phi^{(3)}]}{2}.
\end{align}
This implies that $\Pi_{\hat{n}, -a}$ is also a $Q$-bisecting plane, which contradicts the uniqueness of the $Q$-bisecting plane orthogonal to $\hat{n}$ unless $a = 0$.
Since $\hat{n}$ is arbitrary, every $Q$-bisecting plane of $\Phi^{(3)}$ passes through the origin.

We next show that $\Phi^{(3)}$ is invariant under $O(3)$ rotations about the origin.
Consider an arbitrary point $\boldsymbol{x}_{\parallel,0}$ in the $(t, x, y)$ space.
For any unit vector $\hat{n}$ orthogonal to $\boldsymbol{x}_{\parallel,0}$, the plane defined by $\hat{n} \cdot \boldsymbol{x}_{\parallel} = 0$ contains $\boldsymbol{x}_{\parallel,0}$.
We have shown above that this plane is the $Q$-bisecting plane orthogonal to $\hat{n}$ and is also a turning plane of $\Phi^{(3)}$.
The derivative normal to this plane therefore vanishes at $\boldsymbol{x}_{\parallel,0}$ as
\begin{align}
\hat{n} \cdot \nabla_{\parallel} \Phi^{(3)}
\Big|_{\boldsymbol{x}_{\parallel}=\boldsymbol{x}_{\parallel,0}}
&=
0.
\end{align}
An infinitesimal $O(3)$ rotation that moves $\boldsymbol{x}_{\parallel,0}$ in the direction $\hat{n}$ is
\begin{align}
\boldsymbol{x}_{\parallel,0}
&\longrightarrow
\boldsymbol{x}_{\parallel,0} + \epsilon \hat{n}.
\end{align}
The corresponding variation of the configuration is
\begin{align}
\delta \Phi^{(3)}
&=
\epsilon \hat{n} \cdot \nabla_{\parallel} \Phi^{(3)}
\Big|_{\boldsymbol{x}_{\parallel}=\boldsymbol{x}_{\parallel,0}}
=
0.
\end{align}
This holds for every point $\boldsymbol{x}_{\parallel,0}$ and every direction $\hat{n}$ orthogonal to $\boldsymbol{x}_{\parallel,0}$.
Therefore, $\Phi^{(3)}$ is invariant under $O(3)$ rotations about the origin.

It remains to relate $\Phi^{(3)}$ to the original bounce configuration.
Reflecting either side of $\Phi^{(2)}$ across $t = 0$ gives two configurations, which we denote by $\Phi^{(3)}_\pm$.
Both of them are minimizers of $R$ and possess reflection symmetries about $x = 0$, $y = 0$, and $t = 0$.
By the argument above, both are $O(3)$ symmetric and, since they agree with each other on $t = 0$, they must coincide everywhere.
This immediately means $\Phi^{(2)} = \Phi^{(3)}$.
Repeating the same argument for the preceding reflections gives $\Phi_B = \Phi^{(1)} = \Phi^{(2)} = \Phi^{(3)}$, thus proving the $O(3)$ symmetry of the original bounce.

%%%%%%%%%%%%%%%%%%%%%%%%%%%%%%%%%%%%%%%%%%%%%%%%%%%
\section{Symmetry of bounce seeded by a global string}
\label{sec:main_CS}
%%%%%%%%%%%%%%%%%%%%%%%%%%%%%%%%%%%%%%%%%%%%%%%%%%

In the case of a bounce seeded by a global cosmic string, the scaling properties differ from those in the case of a domain wall, requiring a modification of the reduced variational problem (Eq.~(\ref{eq:reduced_CS}) below) and an extra assumption (assumption (B4) below).
As in the domain-wall case, the Euler--Lagrange equations in this section are understood in the weak sense.

%%%%%%%%%%%%%%%%%%%%%%%%%%%%%%%%%%%%%%%%%%%%%%%%%%%
\subsection{Setup}
%%%%%%%%%%%%%%%%%%%%%%%%%%%%%%%%%%%%%%%%%%%%%%%%%%

We consider the bounce solutions seeded by a global cosmic string.
We denote by $\Phi_A$ the complete set of independent real scalar components.
Although the setup always includes a complex scalar field, its real and imaginary parts simply are counted as separate independent components of $\Phi_A$.
With this convention, the Euclidean action takes the form
\begin{align}
S_E[\Phi]
&=
\int d^4x \left[ \frac{1}{2} \sum_A (\partial_\mu \Phi_A)^2 + V(\Phi) \right].
\label{eq:S_CS}
\end{align}
We denote the coordinates perpendicular to the string by 
\begin{align}
\boldsymbol{x}_{\perp}
&\equiv
(x_{\perp,1}, x_{\perp,2})
\equiv
(x, y),
\end{align}
and use $(r, \theta)$ as polar coordinates in this plane.
The coordinates parallel to the Euclidean string world sheet are defined by
\begin{align}
\boldsymbol{x}_{\parallel}
&\equiv
(x_{\parallel,1}, x_{\parallel,2})
\equiv
(t, z).
\end{align}
The background string configuration is then written as $\Phi_{\mathrm{CS}}(\boldsymbol{x}_{\perp})$ (where the subscript CS stands for ``cosmic string'').

The action difference relative to the background string is given by
\begin{align}
B[\Phi]
&\equiv
\int d^4x \left[ \frac{1}{2} \sum_A \left( |\nabla_{\parallel} \Phi_A|^2 + |\nabla_{\perp} \Phi_A|^2 - |\nabla_{\perp} \Phi_{A, \mathrm{CS}}|^2 \right) + V(\Phi) - V(\Phi_{\mathrm{CS}}) \right].
\end{align}
The leading contribution to the decay rate is
\begin{align}
\Gamma
&\sim
\exp \bigl( - B[\Phi_B] \bigr),
\end{align}
where $\Phi_B$ denotes a bounce solution.
As in the domain-wall case, we require the bounce configuration to approach the background far from the nucleation region, as specified by the following boundary conditions
\begin{align}
\Phi_{A, B}(\boldsymbol{x}_{\parallel}, \boldsymbol{x}_{\perp})
&\to
\Phi_{A, \mathrm{CS}}(\boldsymbol{x}_{\perp})
\qquad
(|\boldsymbol{x}_{\parallel}| \to \infty),
\label{eq:CSBC1}
\\
\Phi_{A, B}(\boldsymbol{x}_{\parallel}, r, \theta)
&\to
\Phi_{A, \mathrm{CS}}(r, \theta)
\qquad
(r \to \infty).
\label{eq:CSBC2}
\end{align}
Among the non-background solutions of the Euclidean equations of motion satisfying Eqs.~\eqref{eq:CSBC1} and~\eqref{eq:CSBC2}, we refer to any solution that attains the smallest value of $B[\Phi]$ as a bounce.
We consider systems admitting at least one bounce with a finite action difference, without assuming uniqueness or excluding continuous families of bounces.
We also leave the analysis of negative modes and the fluctuation spectrum beyond the scope of this paper.

%%%%%%%%%%%%%%%%%%%%%%%%%%%%%%%%%%%%%%%%%%%%%%%%%%%
\subsection{Statement of the Theorem}
\label{subsec:Theorem_CS}
%%%%%%%%%%%%%%%%%%%%%%%%%%%%%%%%%%%%%%%%%%%%%%%%%%

In contrast to the domain-wall case, the Derrick relation associated with rescaling the two-dimensional subspace parallel to the string gives $Q[\Phi] = 0$, where $Q$ is defined in the next subsection.
To show the existence of a $Q$-splitting line for minimizers of the reduced problem introduced below, we use the stability of the background string to ensure that the transverse energy difference is non-negative in the asymptotic region.

Before stating the assumptions, we introduce quantities associated with the transverse zero modes of the background string.
First, for a transverse configuration $\varphi(\boldsymbol{x}_{\perp})$ satisfying the same transverse boundary conditions as $\Phi_{\mathrm{CS}}(\boldsymbol{x}_{\perp})$, we define the transverse energy difference by
\begin{align}
\Delta E_\perp[\varphi]
&\equiv
\int d^2x_{\perp} \left[ \frac{1}{2} \sum_A \left( |\nabla_{\perp} \varphi_A|^2 - |\nabla_{\perp} \Phi_{A, \mathrm{CS}}|^2 \right) + V(\varphi) - V(\Phi_{\mathrm{CS}}) \right].
\end{align}
Although the transverse energy of a global string is infrared divergent, the difference $\Delta E_\perp[\varphi]$ is finite for configurations that approach the background sufficiently rapidly.
The class of field configurations considered in our analysis will be specified below when we introduce the reduced variational problem.
Next, we introduce the zero-mode family to specify which configurations we exclude from the reduced problem below.
For a transverse configuration $\Phi_A(\boldsymbol{x}_{\parallel}, \boldsymbol{x}_{\perp}) = \varphi_A(\boldsymbol{x}_{\perp})$, the equation of motion
\begin{align}
- \nabla_{\parallel}^2 \Phi_A - \nabla_{\perp}^2 \Phi_A + \frac{\partial V}{\partial \Phi_A}
&=
0,
\label{eq:eom_full}
\end{align}
reduces to the transverse equations of motion
\begin{align}
- \nabla_{\perp}^2 \varphi_A + \frac{\partial V}{\partial \varphi_A}
&=
0.
\label{eq:eom_transverse}
\end{align}

Now consider a smooth deformation of the full field starting from the background configuration $\Phi(\boldsymbol{x}_{\parallel}, \boldsymbol{x}_{\perp}) = \Phi_{\mathrm{CS}}(\boldsymbol{x}_{\perp})$, allowing the transverse deformation to continuously vary with $\boldsymbol{x}_{\parallel}$.
At every stage of the deformation and at every $\boldsymbol{x}_{\parallel}$, we require the transverse profile $\Phi(\boldsymbol{x}_{\parallel}, \cdot )$ to satisfy Eq.~(\ref{eq:eom_transverse}) with the same transverse boundary conditions as $\Phi_{\mathrm{CS}}(\boldsymbol{x}_{\perp})$.
Then each infinitesimal change in the profile is a transverse zero mode, as follows by differentiating Eq.~(\ref{eq:eom_transverse}) along the deformation at fixed $\boldsymbol{x}_{\parallel}$.
We denote by $\mathcal{M}_0$ the set of continuous transverse configurations that can be reached this way, including $\Phi_{\mathrm{CS}}(\boldsymbol{x}_{\perp})$ itself.
We then define the pure zero-mode sector $\mathcal{Z}_0$, the set of full continuous configurations whose transverse configuration belongs to $\mathcal{M}_0$ for every fixed $\boldsymbol{x}_{\parallel}$, as
\begin{align}
\mathcal{Z}_0
&\equiv
\left\{ \Phi \, \middle| \, \Phi(\boldsymbol{x}_{\parallel}, \boldsymbol{x}_{\perp}) \in \mathcal{M}_0\text{ for every fixed }\boldsymbol{x}_{\parallel} \right\}.
\end{align}
We do not specify the physical origin or explicit form of these deformations.

With these definitions, we impose the following assumptions.
\begin{itemize}
\item[\textbf{(B1)}]
There exists a non-background minimizer of the reduced variational problem introduced below, in which $K[\Phi]$ is minimized subject to $Q[\Phi] = 0$, among configurations excluding the pure zero-mode sector $\mathcal{Z}_0$.

\item[\textbf{(B2)}]
Every minimizer of the reduced variational problem introduced below is real analytic as a function of the Euclidean coordinates at every finite point.\footnote{
A function is said to be real analytic if it can be represented locally by a convergent power series.}

\item[\textbf{(B3)}]
For an arbitrary direction in the two-dimensional Euclidean subspace parallel to the string ({\it i.e.}, the $\boldsymbol{x}_{\parallel}$ plane), the functions $Q^a_\pm$ defined below are continuous in $a$.

\item[\textbf{(B4)}]
For every transverse configuration $\varphi$ satisfying the boundary conditions and sufficiently close to $\Phi_{\mathrm{CS}}$, the transverse energy difference satisfies $\Delta E_\perp[\varphi] \geq 0$.
Equality holds if and only if $\varphi \in \mathcal{M}_0$.
\end{itemize}
Several comments are in order for these assumptions.
First, assumption~\textbf{(B1)} requires the existence of a non-background minimizer of the reduced variational problem introduced in the next subsection.
As shown there, rescaling the coordinates parallel to the string maps a minimizer to another minimizer.
Even after identifying minimizers related by such rescalings, several distinct minimizers or a continuous family of minimizers may exist.
Our argument applies to every such minimizer.
Second, the analyticity of solutions to nonlinear elliptic equations has been studied extensively in the mathematical literature \cite{Mingione:2006reg}.
For the system considered here, sufficiently regular solutions are known to be real analytic if the potential is real analytic~\cite{Morrey1958Interior}.
In this paper, we adopt real analyticity as an explicit assumption on minimizers through assumption~\textbf{(B2)}.
Finally, assumption~\textbf{(B4)} expresses the classical stability of the background string against sufficiently small transverse deformations.
It allows the transverse energy to remain unchanged along the general zero-mode family $\mathcal{M}_0$, while requiring it to increase under all other sufficiently small transverse deformations.

Under these assumptions, we state the main theorem of this section.

\begin{theorem}
\label{thm:CS_symmetry}
Every non-background solution of the Euclidean equations of motion that attains the least value of $B[\Phi]$ is invariant under $O(2)$ transformations in the two-dimensional Euclidean subspace parallel to the global cosmic string.
\end{theorem}

%%%%%%%%%%%%%%%%%%%%%%%%%%%%%%%%%%%%%%%%%%%%%%%%%%%
\subsection{Modification of the Reduced Problem}
%%%%%%%%%%%%%%%%%%%%%%%%%%%%%%%%%%%%%%%%%%%%%%%%%%

As in the domain-wall case, we define
\label{subsec:reduction_CS}
\begin{align}
K[\Phi]
&\equiv
\frac{1}{2} \int d^2x_{\parallel} \, d^2x_{\perp} \sum_A \left| \nabla_{\parallel} \Phi_A \right|^2,
\\
Q[\Phi]
&\equiv
\int d^2x_{\parallel} \, \Delta E_\perp \bigl[ \Phi(\boldsymbol{x}_{\parallel}, \boldsymbol{x}_{\perp}) \bigr],
\end{align}
which together give the total Euclidean action difference $B[\Phi] = K[\Phi] + Q[\Phi]$.
Here $K[\Phi]$ contains the gradient term in the $\boldsymbol{x}_{\parallel}$-subspace, and $Q[\Phi]$ contains the others.
This decomposition is based on the transformation properties under rescaling in the directions parallel to the string.
Indeed, under the scaling transformation $\Phi^\sigma(\boldsymbol{x}_{\parallel}, \boldsymbol{x}_{\perp}) = \bar{\Phi}(\boldsymbol{x}_{\parallel}/\sigma, \boldsymbol{x}_{\perp}) = \bar{\Phi}(\boldsymbol{x}_{\parallel}', \boldsymbol{x}_{\perp})$, the functionals $K$ and $Q$ transform as
\begin{align}
K[\Phi^\sigma]
&=
K[\bar{\Phi}],
\\
Q[\Phi^\sigma]
&=
\sigma^2 Q[\bar{\Phi}].
\end{align}
Note that, unlike the case with domain walls, the functional $K$ is scale invariant.

For a solution of the equations of motion, stationarity under this rescaling gives
\begin{align}
\left. \frac{dB}{d\sigma} \right|_{\sigma = 1}
&=
0
~\longrightarrow~
Q[\Phi]
=
0.
\end{align}
The Derrick relation~\cite{Derrick:1964ww} shows that the reduced problem used in the domain-wall case must be modified.
Since the background string itself satisfies
\begin{align}
K[\Phi_{\mathrm{CS}}]
&=
Q[\Phi_{\mathrm{CS}}]
=
0,
\end{align}
it would be a trivial minimizer of $K[\Phi]$ subject to $Q[\Phi] = 0$ and must therefore be excluded from the reduced problem.

More generally, every configuration $\Phi \in \mathcal{Z}_0$ satisfies $\Delta E_\perp[\Phi(\boldsymbol{x}_{\parallel}, \boldsymbol{x}_{\perp})] = 0$ for every fixed $\boldsymbol{x}_{\parallel}$, and hence
\begin{align}
Q[\Phi]
&=
0
\qquad
(\Phi \in \mathcal{Z}_0).
\end{align}
We therefore exclude the entire pure zero-mode sector $\mathcal{Z}_0$, rather than only the background configuration, and define the modified reduced problem as
\begin{align}
\text{Minimize~}
K[\Phi]
\text{~subject~to~}
Q[\Phi]
&=
0
\text{~for~}
\Phi
\notin
\mathcal{Z}_0,
\label{eq:reduced_CS}
\end{align}
among continuous field configurations that satisfy the boundary conditions and have finite $K[\Phi]$.

Several comments are in order for the modified reduced problem.
First, the exclusion of $\mathcal{Z}_0$ removes only the background solution from the solutions of the Euclidean equations of motion satisfying the boundary conditions.
Indeed, suppose that $\Phi \in \mathcal{Z}_0$ satisfies the Euclidean equations of motion.
By definition, its transverse configuration satisfies the transverse equations of motion for every fixed $\boldsymbol{x}_{\parallel}$.
Subtracting the transverse equations of motion (\ref{eq:eom_transverse}) from the full equations of motion (\ref{eq:eom_full}), we obtain
\begin{align}
- \nabla_{\parallel}^2 \Phi_A
&=
0.
\end{align}
Together with the boundary condition at $|\boldsymbol{x}_{\parallel}| \to \infty$, this implies $\Phi = \Phi_{\mathrm{CS}}$.
In particular, the bounce $\Phi_B$ is included among the admissible configurations of the modified reduced problem, since it satisfies the Derrick relation $Q[\Phi_B] = 0$ and lies outside ${\mathcal{Z}_0}$ from the argument above.
Second, every configuration included in the modified reduced problem satisfies $K[\Phi] > 0$.
If $K[\Phi] = 0$, the configuration is independent of $\boldsymbol{x}_{\parallel}$ almost everywhere, and the boundary condition at $|\boldsymbol{x}_{\parallel}| \to \infty$ then implies that $\Phi$ agrees almost everywhere with $\Phi_{\mathrm{CS}}$.
Since both $\Phi$ and $\Phi_{\mathrm{CS}}$ are continuous, this equality holds everywhere.
Thus, configurations with $K[\Phi] = 0$ belong to $\mathcal{Z}_0$ and are excluded from the modified reduced problem.
Third, a solution of the modified reduced problem is referred to as a minimizer.
The argument above does not by itself show that the minimum of $K[\Phi]$ is attained in the admissible class.
The existence of a non-background minimizer is therefore imposed separately in assumption~\textbf{(B1)}.

Before moving on to the proof, we discuss some properties of the minimizers of the modified reduced problem.
Let $\Phi_M$ be such a minimizer.
At $\Phi = \Phi_M$, $Q[\Phi]$ can be varied at first order, as shown in Appendix~\ref{app:multiplier}.
The stationary condition under the constraint $Q[\Phi] = 0$ can therefore be written as
\begin{align}
\delta \left( K[\Phi_M] + \mu Q[\Phi_M] \right)
&=
0,
\label{eq:stationary_CS}
\end{align}
where $\mu$ is a Lagrange multiplier.
Equivalently, $\Phi_M$ satisfies
\begin{align}
- \nabla_{\parallel}^2 \Phi_{A, M} + \mu \left( - \nabla_{\perp}^2 \Phi_{A, M} + \left. \frac{\partial V}{\partial \Phi_A} \right|_{\Phi_M} \right)
&=
0.
\label{eq:eom_minimizer_CS}
\end{align}
Applying the stationary condition (\ref{eq:stationary_CS}) to a scaling of the $\boldsymbol{x}_{\parallel}$ coordinates gives
\begin{align}
2 \mu Q[\Phi_M]
&=
0.
\end{align}
In contrast to the domain-wall case, this scaling relation does not determine the sign of the Lagrange multiplier because $Q[\Phi_M] = 0$.
We show that $\mu > 0$ in Appendix~\ref{app:sign_mu}.
We therefore write
\begin{align}
\mu
&=
\lambda^2,
\qquad
\lambda
>
0.
\end{align}
The positivity of the Lagrange multiplier allows a minimizer to be mapped to a solution of the original Euclidean equations of motion by an appropriate rescaling in the $\boldsymbol{x}_{\parallel}$ directions, as shown in the next subsection.

%%%%%%%%%%%%%%%%%%%%%%%%%%%%%%%%%%%%%%%%%%%%%%%%%%
\subsection{Proof}
%%%%%%%%%%%%%%%%%%%%%%%%%%%%%%%%%%%%%%%%%%%%%%%%%%

In this subsection, we prove Theorem~\ref{thm:CS_symmetry} using the modified reduced problem introduced above.
First, using the positivity of the Lagrange multiplier proven in Appendix~\ref{app:sign_mu}, we show that an appropriately rescaled minimizer is a bounce and that every bounce is also a minimizer of the modified reduced problem.
We then show the existence and uniqueness of a finite $Q$-splitting line in every direction in the $\boldsymbol{x}_{\parallel}$ subspace, using assumption~\textbf{(B4)} to control the transverse energy difference in the asymptotic region and assumption~\textbf{(B3)} to ensure continuity.
We also show that the reflected configurations remain in the admissible class despite the exclusion of $\mathcal{Z}_0$.
Finally, we use a reflection argument similar to the one used in the domain-wall case to prove the $O(2)$ symmetry of every bounce.

%%%%%%%%%%%%%%%%%%%%%%%%%%%%%%%%%%%%%%%%%%%%%%%%%%
\paragraph{Step 1: Relation between the modified reduced problem and the bounce}
\leavevmode\par\nobreak
%%%%%%%%%%%%%%%%%%%%%%%%%%%%%%%%%%%%%%%%%%%%%%%%%%

\noindent
We first show that any minimizer of the modified reduced problem can be mapped to a bounce by rescaling the $\boldsymbol{x}_{\parallel}$ coordinates.
Let $\Phi_M$ be an arbitrary minimizer.
Its Lagrange multiplier can be written as $\mu = \lambda^2$ with $\lambda > 0$.
We introduce $\boldsymbol{x}_{\parallel}' \equiv \boldsymbol{x}_{\parallel}/\lambda$ and define
\begin{align}
\widetilde{\Phi}(\boldsymbol{x}_{\parallel}, \boldsymbol{x}_{\perp})
&=\Phi_M(\boldsymbol{x}_{\parallel}/\lambda, \boldsymbol{x}_{\perp})
=
\Phi_M(\boldsymbol{x}_{\parallel}', \boldsymbol{x}_{\perp}).
\end{align}
Substituting this rescaling into the original Euclidean equations of motion gives
\begin{align}
- \nabla_{\parallel}^2 \widetilde{\Phi}_A - \nabla_{\perp}^2 \widetilde{\Phi}_A + \left. \frac{\partial V}{\partial \Phi_A} \right|_{\widetilde{\Phi}}
&=
\frac{1}{\lambda^2} \left[ - \nabla_{\boldsymbol{x}_{\parallel}'}^2 \Phi_{A, M} + \lambda^2 \left( - \nabla_{\perp}^2 \Phi_{A, M} + \left. \frac{\partial V}{\partial \Phi_A} \right|_{\Phi_M} \right) \right]
=
0,
\end{align}
where the last equality follows from Eq.~(\ref{eq:eom_minimizer_CS}).
Since $\widetilde{\Phi}$ satisfies the Euclidean equations of motion, the Derrick relation gives $Q[\widetilde{\Phi}] = 0$.
Together with the scale invariance of $K$, this yields
\begin{align}
B[\widetilde{\Phi}]
&=
K[\widetilde{\Phi}]
=
K[\Phi_M]
>
0.
\end{align}
Thus, $\widetilde{\Phi}$ is a non-background solution of the Euclidean equations of motion.

Let $\Phi_{\mathrm{sol}}$ be an arbitrary non-background solution of the Euclidean equations of motion.
It is an admissible configuration of the modified reduced problem since its Derrick relation gives $Q[\Phi_{\mathrm{sol}}] = 0$ and since the result of the previous subsection implies that $\Phi_{\mathrm{sol}} \notin \mathcal{Z}_0$.
The minimizing property of $\Phi_M$ then gives
\begin{align}
K[\Phi_M]
&\leq
K[\Phi_{\mathrm{sol}}].
\end{align}
Since both $\widetilde{\Phi}$ and $\Phi_{\mathrm{sol}}$ satisfy $Q = 0$, we obtain
\begin{align}
B[\widetilde{\Phi}]
&=
K[\Phi_M]
\leq
K[\Phi_{\mathrm{sol}}]
=
B[\Phi_{\mathrm{sol}}].
\end{align}
Thus, $\widetilde{\Phi}$ attains the least value of $B[\Phi]$ among the non-background solutions of the Euclidean equations of motion and is therefore a bounce.

Conversely, let $\Phi_B$ be an arbitrary bounce.
It is an admissible configuration of the modified reduced problem because $Q[\Phi_B] = 0$ and $\Phi_B \notin \mathcal{Z}_0$, and thus
\begin{align}
K[\Phi_M]
&\leq
K[\Phi_B].
\end{align}
On the other hand, the definition of the bounce, together with $Q[\Phi_B] = Q[\widetilde{\Phi}] = 0$, gives
\begin{align}
K[\Phi_B]
&=
B[\Phi_B]
\leq
B[\widetilde{\Phi}]
=
K[\Phi_M].
\end{align}
Therefore we find
\begin{align}
K[\Phi_B]
&\leq
K[\Phi_M]
\leq
K[\Phi_B],
\end{align}
and hence
\begin{align}
K[\Phi_B]
&=
K[\Phi_M],
\end{align}
which shows that every bounce is also a minimizer of the modified reduced problem.

We next prove a property of non-background minimizers that we use in Step~2.
Let $\Phi_M$ be an arbitrary non-background minimizer, $\boldsymbol{n}$ an arbitrary direction in the $\boldsymbol{x}_{\parallel}$ subspace, and $a$ any finite real number.

Suppose that the transverse equations of motion hold throughout the half-plane $\boldsymbol{x}_{\parallel} \cdot \boldsymbol{n} > a$, so that
\begin{align}
- \nabla_{\perp}^2 \Phi_{A, M}
+ \left. \frac{\partial V}{\partial \Phi_A} \right|_{\Phi_M}
&=
0
\qquad
(\boldsymbol{x}_{\parallel} \cdot \boldsymbol{n} > a).
\end{align}
Equation~\eqref{eq:eom_minimizer_CS} then gives
\begin{align}
\nabla_{\parallel}^2 \Phi_{A, M}
&=
0
\qquad
(\boldsymbol{x}_{\parallel} \cdot \boldsymbol{n} > a).
\end{align}
The function $\nabla_{\parallel}^2 \Phi_{A, M}$ is real analytic.
Its vanishing in this half plane therefore implies
\begin{align}
\nabla_{\parallel}^2 \Phi_{A, M}
&=
0,
\end{align}
at every finite point.
The boundary condition at $|\boldsymbol{x}_{\parallel}| \to \infty$ then implies $\Phi_M = \Phi_{\mathrm{CS}} \in \mathcal{Z}_0$.
This contradicts $\Phi_M \notin \mathcal{Z}_0$.
The transverse equations of motion must therefore fail at some point $(\boldsymbol{x}_{\parallel,0}, \boldsymbol{x}_{\perp,0})$ with $\boldsymbol{x}_{\parallel,0}$ in this half-plane.

We use this result to show that every half-plane contains a finite region in which the transverse profile lies outside $\mathcal{M}_0$.
From Eq.~\eqref{eq:eom_minimizer_CS}, we have
\begin{align}
- \nabla_{\perp}^2 \Phi_{A, M} + \left. \frac{\partial V}{\partial \Phi_A} \right|_{\Phi_M}
&=
\frac{1}{\mu} \nabla_{\parallel}^2 \Phi_{A, M}.
\end{align}
The right-hand side is continuous and remains nonzero at $\boldsymbol{x}_{\perp} = \boldsymbol{x}_{\perp,0}$ throughout a sufficiently small disk centered at $\boldsymbol{x}_{\parallel,0}$.
The disk can be chosen so that it fits entirely within the half-plane.
By definition, a transverse profile of $\Phi_M$ belonging to $\mathcal{M}_0$ satisfies the transverse equations of motion.
Consequently, $\Phi_M(\boldsymbol{x}_{\parallel}, \boldsymbol{x}_{\perp})$ does not belong to $\mathcal{M}_0$ for any $\boldsymbol{x}_{\parallel}$ in the disk.
Every half-plane $\boldsymbol{x}_{\parallel} \cdot \boldsymbol{n} > a$ thus contains a disk with this property.
This conclusion applies to every non-background minimizer of the modified reduced problem.

%%%%%%%%%%%%%%%%%%%%%%%%%%%%%%%%%%%%%%%%%%%%%%%%%%
\paragraph{Step 2: Existence and uniqueness of $Q$-splitting lines}
\leavevmode\par\nobreak
%%%%%%%%%%%%%%%%%%%%%%%%%%%%%%%%%%%%%%%%%%%%%%%%%%

\noindent
We next consider an arbitrary minimizer $\Phi_M$ of the modified reduced problem.
As shown in Step~1, every bounce is included in this class.
We show that a $Q$-splitting line exists in every direction in the $\boldsymbol{x}_{\parallel}$ subspace.
The situation differs from the domain-wall case because the constraint gives $Q[\Phi_M] = 0$.
Continuity alone therefore does not guarantee the existence of a $Q$-splitting line at a finite position.
We use assumption \textbf{(B4)} to derive the required sign inequalities in the sufficiently far region.
As in the domain-wall case, we first consider lines orthogonal to the $t$ direction.
The same argument applies to any other direction in the $\boldsymbol{x}_{\parallel}$ subspace.

For an arbitrary minimizer, we define
\begin{align}
K(t)
&\equiv
\frac{1}{2}
\int dz \, d^2x_{\perp}
\sum_A
\left| \nabla_{\parallel} \Phi_{A, M}(t, z, \boldsymbol{x}_{\perp}) \right|^2,
\\
Q(t)
&\equiv
\int dz \, \Delta E_\perp \bigl[ \Phi_M(t, z, \boldsymbol{x}_{\perp}) \bigr].
\end{align}
The contributions from the two sides of the line $t = a$ are
\begin{align}
K_+^a
&\equiv
\int_a^\infty dt \, K(t),
\qquad
K_-^a
\equiv
\int_{-\infty}^a dt \, K(t),
\\
Q_+^a
&\equiv
\int_a^\infty dt \, Q(t),
\qquad
Q_-^a
\equiv
\int_{-\infty}^a dt \, Q(t).
\end{align}
These quantities satisfy
\begin{align}
K[\Phi_M]
&=
K_+^a + K_-^a,
\qquad
Q[\Phi_M]
=
Q_+^a + Q_-^a.
\end{align}
As in the domain-wall case, we introduce the configurations obtained by reflecting $\Phi_M$ about the line $t = a$,
\begin{align}
\Phi_+^a(t, z, \boldsymbol{x}_{\perp})
&\equiv
\Phi_M(a + |t - a|, z, \boldsymbol{x}_{\perp}),
\\
\Phi_-^a(t, z, \boldsymbol{x}_{\perp})
&\equiv
\Phi_M(a - |t - a|, z, \boldsymbol{x}_{\perp}).
\end{align}
The configurations $\Phi_+^a$ and $\Phi_-^a$ are constructed from the larger-$t$ and smaller-$t$ sides of the line, respectively.
They satisfy
\begin{align}
K[\Phi_\pm^a]
&=
2K_\pm^a,
\qquad
Q[\Phi_\pm^a]
=
2Q_\pm^a.
\end{align}
We refer to the line $t = a$ as a $Q$-splitting line when
\begin{align}
Q_+^a
&=
Q_-^a
=
\frac{1}{2} Q[\Phi_M].
\end{align}
By the constraint of the modified reduced problem, we have $Q[\Phi_M] = 0$.
Thus, the line $t = a$ is a $Q$-splitting line when
\begin{align}
Q_+^a
&=
Q_-^a
=
0.
\end{align}
In the domain-wall case, as the position $a$ of the plane is varied from $- \infty$ to $+ \infty$, $Q_+^a$ approaches $Q[\Phi_M]( < 0)$ and $0$, respectively.
Since $Q[\Phi_M]/2$ lies strictly between these two values, the continuity of $Q_+^a$ guarantees that it is attained at a finite position.
In the present case, however, $Q[\Phi_M] = 0$ and thus $Q_+^a$ approaches zero in both limits.
Its continuity alone therefore does not imply that it vanishes at any finite position.
We instead use assumption~\textbf{(B4)} to obtain a nonpositive value and a nonnegative value of $Q_+^a$ at two finite positions, and then use assumption~\textbf{(B3)} to show that $Q_+^a$ vanishes somewhere between them.

The boundary condition at $|\boldsymbol{x}_{\parallel}| \to \infty$ is understood to mean that, for sufficiently large $|\boldsymbol{x}_{\parallel}|$, the transverse configuration $\Phi_M(t, z, \boldsymbol{x}_{\perp})$ is sufficiently close to $\Phi_{\mathrm{CS}}(\boldsymbol{x}_{\perp})$ for assumption~\textbf{(B4)} to apply.
Since $|\boldsymbol{x}_{\parallel}| = \sqrt{t^2 + z^2} \geq |t|$, we can therefore choose a finite $T > 0$ such that this holds whenever $|t| > T$, independently of $z$.
Assumption~\textbf{(B4)} then gives
\begin{align}
\Delta E_\perp \bigl[ \Phi_M(t, z, \boldsymbol{x}_{\perp}) \bigr]
&\geq
0
\qquad
(|t| > T),
\end{align}
and equality holds only when the transverse configuration $\Phi_M(t, z, \boldsymbol{x}_{\perp})$ belongs to $\mathcal{M}_0$.
It follows that
\begin{align}
Q(t)
&\geq
0
\qquad
(|t| > T).
\end{align}
Integrating this over $t > T$ gives
\begin{align}
Q_+^T
&=
\int_T^\infty dt \, Q(t)
\geq
0.
\end{align}
On the other hand, using $Q[\Phi_M] = 0$, we find
\begin{align}
Q_+^{-T}
&=
Q[\Phi_M] - \int_{-\infty}^{-T} dt \, Q(t)
=
- \int_{-\infty}^{-T} dt \, Q(t)
\leq
0.
\end{align}
Assumption~\textbf{(B3)} ensures that $Q_+^a$ is continuous in $a$.
Therefore, there must be a finite $a_*$ at which
\begin{align}
Q_+^{a_*}
&=
0.
\end{align}
Since $Q[\Phi_M] = Q_+^{a_*} + Q_-^{a_*} = 0$, we also have
\begin{align}
Q_-^{a_*}
&=
0.
\end{align}
Thus, the line $t = a_*$ is a $Q$-splitting line.

Before applying the minimizing property of $\Phi_M$ to the reflected configurations, we must verify that they lie outside $\mathcal{Z}_0$.
Since $a_*$ is finite, the result of Step~1 applies to both half-planes separated by $t = a_*$.
The half-plane $t > a_*$ contains a small disk throughout which the transverse configuration $\Phi_M(\boldsymbol{x}_{\parallel}, \boldsymbol{x}_{\perp})$ does not belong to $\mathcal{M}_0$.
The reflected configuration $\Phi_+^{a_*}$ agrees with $\Phi_M$ in this half-plane, and thus the transverse configuration of the former remains outside $\mathcal{M}_0$ throughout the disk.
Since a configuration is in $\mathcal{Z}_0$ only when its transverse profile belongs to $\mathcal{M}_0$ for every $\boldsymbol{x}_{\parallel}$, we have
\begin{align}
\Phi_+^{a_*}
&\notin
\mathcal{Z}_0.
\end{align}
The same logic applies to the half-plane $t < a_*$ and the reflected configuration $\Phi_-^{a_*}$, and thus
\begin{align}
\Phi_-^{a_*}
&\notin
\mathcal{Z}_0.
\end{align}
Together with
\begin{align}
Q[\Phi_\pm^{a_*}]
&=
2Q_\pm^{a_*}
=
0,
\end{align}
these relations show that both reflected configurations are included in the modified reduced problem.

Since $\Phi_M$ minimizes $K[\Phi]$ in the modified reduced problem, we have
\begin{align}
K[\Phi_M]
&\leq
K[\Phi_\pm^{a_*}]
=
2K_\pm^{a_*}.
\end{align}
Combining these inequalities with
\begin{align}
K_+^{a_*} + K_-^{a_*}
&=
K[\Phi_M],
\end{align}
we obtain
\begin{align}
K_+^{a_*}
&=
K_-^{a_*}
=
\frac{1}{2} K[\Phi_M].
\end{align}
For notational simplicity, we shift the $t$ coordinate so that $a_* = 0$.
The relations above then give
\begin{align}
K[\Phi_\pm^0]
&=
K[\Phi_M],
\qquad
Q[\Phi_\pm^0]
=
Q[\Phi_M]
=
0.
\end{align}
Thus, both reflected configurations are also minimizers of the modified reduced problem.

Both $\Phi_M$ and $\Phi_\pm^0$ are minimizers of the modified reduced problem.
They are therefore real analytic by assumption~\textbf{(B2)} and, in particular, of class $C^1$.
As in the domain-wall case, differentiating the reflection relation with respect to $t$ and evaluating it at $t = 0$, together with the $C^1$ regularity of the configurations, gives
\begin{align}
\left. \partial_t \Phi_M \right|_{t = 0}
&=
0.
\end{align}
Hence, the $Q$-splitting line is also a turning line.

The uniqueness of the $Q$-splitting line can be proven by contradiction.
Suppose that a second $Q$-splitting line exists at $t = t_1 \neq 0$.
We may take $t_1 > 0$ without loss of generality.
At this line,
\begin{align}
Q_+^{t_1}
&=
Q_-^{t_1}
=
0.
\end{align}
Since $t_1$ is finite, the result of Step~1 ensures that the configurations obtained by reflecting either side of this line lie outside $\mathcal{Z}_0$.
The minimization argument above can therefore be applied to these configurations and gives
\begin{align}
K_+^{t_1}
&=
K_-^{t_1}
=
\frac{K[\Phi_M]}{2}.
\end{align}
The $Q$-splitting line at $t = 0$ also satisfies $K_+^0 = K[\Phi_M]/2$, and hence
\begin{align}
0
&=
K_+^0 - K_+^{t_1}
=
\int_0^{t_1} dt \, K(t).
\end{align}
Since $K(t)$ is non-negative, it vanishes almost everywhere in the region $0 < t < t_1$.
Because $K(t)$ is an integral of squares and $\Phi_M$ is of class $C^1$, both $\partial_t \Phi_M$ and $\partial_z \Phi_M$ vanish throughout this region.
The boundary condition in the $z$ direction then gives
\begin{align}
\Phi_M(t, z, \boldsymbol{x}_{\perp})
&=
\Phi_{\mathrm{CS}}(\boldsymbol{x}_{\perp})
\qquad
(0 < t < t_1).
\end{align}
For fixed $z$ and $\boldsymbol{x}_{\perp}$, each component $\Phi_{A, M}(t, z, \boldsymbol{x}_{\perp})$ is real analytic in $t$ by assumption~\textbf{(B2)}.
Since it agrees with $\Phi_{A, \mathrm{CS}}(\boldsymbol{x}_{\perp})$ for $0 < t < t_1$, the identity theorem used in Step~1 gives
\begin{align}
\Phi_{A, M}(t, z, \boldsymbol{x}_{\perp})
&=
\Phi_{A, \mathrm{CS}}(\boldsymbol{x}_{\perp}),
\end{align}
for every finite $t$.
Thus, $\Phi_M = \Phi_{\mathrm{CS}} \in \mathcal{Z}_0$, in contradiction with $\Phi_M \notin \mathcal{Z}_0$.
Therefore, the $Q$-splitting line orthogonal to the $t$ direction is unique.

The choice of the $t$ direction was arbitrary.
Repeating the argument for any direction in the $\boldsymbol{x}_{\parallel}$ subspace shows that each direction admits a unique $Q$-splitting line orthogonal to it and that this line is also a turning line.

%%%%%%%%%%%%%%%%%%%%%%%%%%%%%%%%%%%%%%%%%%%%%%%%%%
\paragraph{Step 3: Reflection argument for the $O(2)$ symmetry of the bounce}
\leavevmode\par\nobreak
%%%%%%%%%%%%%%%%%%%%%%%%%%%%%%%%%%%%%%%%%%%%%%%%%%

\noindent
As shown in Step~1, an arbitrary bounce $\Phi_B$ is also a minimizer of the modified reduced problem.
We start from $\Phi_B$ and reflect it successively across  the unique $Q$-splitting lines orthogonal to the $z$ and $t$ directions to obtain $\Phi^{(1)}$ and $\Phi^{(2)}$, respectively.
Either side of the $Q$-splitting line can be reflected at each step, and the order of the $t$ and $z$ directions is arbitrary.
We choose the coordinates such that the two reflection lines are given by $z = 0$ and $t = 0$, respectively.
The result in Step~2 shows that each reflected configuration remains outside $\mathcal{Z}_0$ and is again a minimizer of the modified reduced problem.
The second reflection preserves the reflection symmetry introduced in the first step, and therefore $\Phi^{(2)}$ is invariant under reflections about both $z = 0$ and $t = 0$.

The same inversion and uniqueness argument as in the domain-wall case shows that every $Q$-splitting line of $\Phi^{(2)}$ passes through the origin.
Since every $Q$-splitting line is also a turning line, the derivative of $\Phi^{(2)}$ in every angular direction vanishes.
Hence, $\Phi^{(2)}$ is invariant under $O(2)$ transformations in the $\boldsymbol{x}_{\parallel}$ subspace.

It remains to relate $\Phi^{(2)}$ to the original bounce.
By construction, $\Phi^{(2)}$ and $\Phi^{(1)}$ agree in the half-plane used in the second reflection.
Both configurations are minimizers and are therefore real analytic by assumption~\textbf{(B2)}.
The identity theorem used in Step~1 then gives
\begin{align}
\Phi^{(2)}
&=
\Phi^{(1)},
\end{align}
throughout the full Euclidean space.
The same argument applied to the first reflection gives
\begin{align}
\Phi^{(1)}
&=
\Phi_B.
\end{align}
Therefore, the original bounce coincides with $\Phi^{(2)}$ and is itself $O(2)$ symmetric.

%%%%%%%%%%%%%%%%%%%%%%%%%%%%%%%%%%%%%%%%%%%%%%%%%%
\section{Summary and Discussion}
\label{sec:summary}
%%%%%%%%%%%%%%%%%%%%%%%%%%%%%%%%%%%%%%%%%%%%%%%%%%

In this paper, we have proven symmetry theorems for bounce solutions describing vacuum decay seeded by a domain wall or by a global cosmic string in theories of multiple scalar fields in four-dimensional Euclidean spacetime.
Under the assumptions stated in Sec.~\ref{sec:main_DW} and Sec.~\ref{sec:main_CS}, every bounce seeded by a domain wall is $O(3)$ symmetric in the three-dimensional Euclidean subspace parallel to the wall, and every bounce seeded by a global string is $O(2)$ symmetric in the two-dimensional Euclidean subspace parallel to the string.

The proofs in the two cases follow the same basic strategy.
We first formulate a reduced variational problem in which the gradient contribution $K[\Phi]$ parallel to the soliton is minimized while the remaining contribution $Q[\Phi]$ is held fixed.
This formulation follows from the behavior of $K[\Phi]$ and $Q[\Phi]$ under rescaling of the coordinates parallel to the soliton.
We then relate the minimizers of this reduced variational problem to bounce solutions by using an appropriate rescaling under the existence and regularity assumptions stated for each case.
Finally, we characterize the hyperplanes on which the normal derivative of each minimizer vanishes and use a reflection argument to prove the symmetry of every bounce.

The global-string case requires additional arguments because $K[\Phi]$ is invariant under rescaling of the two parallel coordinates and hence the Derrick relation gives $Q[\Phi] = 0$.
In this case, the background solution already attains the minimum $K[\Phi] = 0$, and the constraint $Q[\Phi] = 0$ fails to exclude it from the minimization process.
To address this difficulty, we modify the reduced problem by excluding the pure zero-mode sector $\mathcal{Z}_0$, which contains the background configuration.
We also use real analyticity to show that the reflected configurations remain outside $\mathcal{Z}_0$.
A further difficulty for $Q = 0$ is to prove the existence of a $Q$-splitting line on which the normal derivative of the minimizer vanishes.
We can address this difficulty by assuming local stability of the background solution and by exploiting the resulting non-negativity of $\Delta E_\perp$ in the asymptotic region.
With these additional arguments, we successfully prove that every bounce has the $O(2)$ symmetry.

We comment on the related works in the mathematical literature.
In the domain-wall case, the symmetry of every minimizer of $K[\Phi]$ at fixed $Q[\Phi] = Q_0 < 0$ follows from the cylinder-type theorem for $C^1$ minimizers in Ref.~\cite{Maris:2009sym} under our assumptions.
However, to our knowledge, the correspondence between such minimizers and bounce solutions has not been proven when the boundary condition at infinity is spatially dependent.
In this work, we construct this correspondence by rescaling the coordinates parallel to the wall.
For the global string, the constraint $Q[\Phi] = 0$ precludes a direct application of the cylinder-type theorem.
Even in such cases, with the help of a few additional assumptions, we show that every bounce seeded by a global string possesses the $O(2)$ symmetry.
To our knowledge, there is no general symmetry theorem for solutions of cylinder-type problems with the constraint $Q = 0$.

In phenomenological studies of vacuum decay in the presence of a cosmic string, the bounce is often assumed to have $O(2) \times O(2)$ symmetry, while our theorem guarantees only the $O(2)$ symmetry in the Euclidean directions parallel to the string.
The assumption of the remaining $O(2)$ symmetry does not seem justified in general.
For example, if the dominant decay channel is described by a bubble displaced from the string axis, the corresponding bounce is expected to break the $O(2)$ symmetry about that axis.
Similarly, if the dominant bubble is centered away from a monopole, the bounce is expected to break the $O(3)$ symmetry about the monopole center.
Even when the background soliton is symmetric, a bounce with a bubble displaced from its axis or center may therefore have less symmetry than the background soliton.

We conclude by commenting on possible future work.
One interesting possibility is to extend these symmetry theorems to vacuum decay in the presence of gauged solitons.
Metastable gauged cosmic strings are of particular interest in light of pulsar timing array observations~\cite{NANOGrav:2023hvm}.
Such an extension requires a reduced variational problem that accounts for the gauge degrees of freedom and gauge transformations.
In particular, the components of the gauge fields and field strengths do not all transform in the same way under rescaling of the coordinates parallel to the soliton.
Their transformation properties must therefore be taken into account when formulating the reduced problem and relating its minimizers to least-action bounces.
We leave this extension and the proof of the corresponding symmetry theorems to future work.

%%%%%%%%%%%%%%%%%%%%%%%%%%%%%%%%%%%%%%%%%%%%%%%%%%
\section*{Acknowledgements}
%%%%%%%%%%%%%%%%%%%%%%%%%%%%%%%%%%%%%%%%%%%%%%%%%%

The work of R.J. is supported by JSPS KAKENHI Grant Number 24K07013.

\appendix

%%%%%%%%%%%%%%%%%%%%%%%%%%%%%%%%%%%%%%%%%%%%%%%%%%
\section{Existence of the Lagrange multiplier}
\label{app:multiplier}
%%%%%%%%%%%%%%%%%%%%%%%%%%%%%%%%%%%%%%%%%%%%%%%%%%

In this appendix, we construct a variation of the minimizer $\Phi_M$ along which $Q$ varies at first order.
We first show by contradiction that $\Delta E_\perp[\Phi_M(\boldsymbol{x}_{\parallel}, \boldsymbol{x}_{\perp})]$ differs from zero over a nonzero area of the $\boldsymbol{x}_{\parallel}$ plane.

Suppose that $\Delta E_\perp[\Phi_M(\boldsymbol{x}_{\parallel}, \boldsymbol{x}_{\perp})]$ vanishes everywhere in the $\boldsymbol{x}_{\parallel}$ plane except possibly on a set of zero area.
For example, a smooth curve in this plane has zero area, since the integral of $d^2x_{\parallel}$ over the curve vanishes.
Since $\Phi_M \notin \mathcal{Z}_0$, there is a point $\boldsymbol{x}_{\parallel,0}$ at which the configuration $\Phi_M(\boldsymbol{x}_{\parallel,0}, \boldsymbol{x}_{\perp})$ lies outside $\mathcal{M}_0$.
For each fixed angle $\theta$, we consider the configuration
\begin{align}
\Phi_M \bigl( \boldsymbol{x}_{\parallel,0} + R \boldsymbol{n}_\theta, \boldsymbol{x}_{\perp} \bigr),
\qquad
R
&=
|\boldsymbol{x}_{\parallel} - \boldsymbol{x}_{\parallel,0}|,
\end{align}
where $\boldsymbol{n}_\theta = (\cos \theta, \sin \theta)$ is the unit vector in the $\boldsymbol{x}_{\parallel}$ plane pointing in the direction $\theta$.
Thus, every point on the circle of radius $R$ centered at $\boldsymbol{x}_{\parallel,0}$ takes its field value from the same point on the ray in the direction $\boldsymbol{n}_\theta$.
At $R = 0$, the configuration coincides with $\Phi_M(\boldsymbol{x}_{\parallel,0}, \boldsymbol{x}_{\perp})$ and hence lies outside $\mathcal{Z}_0$.
It is also continuous, since $R$ is a continuous function of $\boldsymbol{x}_{\parallel}$ and $\Phi_M$ is continuous.

Our assumption implies  
\begin{align}
\int_0^{2 \pi} d\theta \int_0^\infty R \, dR \, |\Delta E_\perp [\Phi_M(\boldsymbol{x}_{\parallel,0} + R \boldsymbol{n}_\theta, \boldsymbol{x}_{\perp})]|
&=
0.
\label{eq:app_int_Eabs}
\end{align}
Since the integrand is non-negative, the $\theta$-integrand is zero for almost all $\theta$.
The inner integral also vanishes when the absolute value is removed, and hence, for almost all $\boldsymbol{n}_\theta$, $Q$ for this configuration vanishes
\begin{align}
Q \bigl[ \Phi_M(\boldsymbol{x}_{\parallel,0} + R \boldsymbol{n}_\theta, \boldsymbol{x}_{\perp}) \bigr]
&=
2 \pi \int_0^\infty R \, dR \,
\Delta E_\perp \bigl[ \Phi_M(\boldsymbol{x}_{\parallel,0} + R \boldsymbol{n}_\theta, \boldsymbol{x}_{\perp}) \bigr]
=
0.
\label{eq:app_radial_Q_zero}
\end{align}
On the other hand, since the configuration depends on $\boldsymbol{x}_{\parallel}$ only through $R$, we have the following expression for $K$
\begin{align}
K \bigl[ \Phi_M(\boldsymbol{x}_{\parallel,0} + R \boldsymbol{n}_\theta, \boldsymbol{x}_{\perp}) \bigr]
&=
\pi \int_0^\infty R \, dR \int d^2x_{\perp} \sum_A \left| \frac{\partial}{\partial R} \Phi_{A, M}(\boldsymbol{x}_{\parallel,0} + R \boldsymbol{n}_\theta, \boldsymbol{x}_{\perp}) \right|^2.
\label{eq:app_radial_K}
\end{align}
Averaging Eq.~(\ref{eq:app_radial_K}) over $\theta$, we obtain
\begin{align}
\frac{1}{2 \pi} \int_0^{2\pi} d\theta \, K \bigl[ \Phi_M(\boldsymbol{x}_{\parallel,0} + R \boldsymbol{n}_\theta, \boldsymbol{x}_{\perp}) \bigr]
&=
\frac{1}{2} \int d^2x_{\parallel} \, d^2x_{\perp} \sum_A \left| \partial_R \Phi_{A, M}(\boldsymbol{x}_{\parallel}, \boldsymbol{x}_{\perp}) \right|^2.
\label{eq:app_radial_K_average}
\end{align}
The right-hand side of Eq.~(\ref{eq:app_radial_K_average}) contains only the radial contribution to $K[\Phi_M]$.
Since the contribution from the angular derivative is nonnegative, the left-hand side is at most $K[\Phi_M]$.
Therefore, for a set of directions $\theta$ of positive angular measure, we have
\begin{align}
K \bigl[ \Phi_M(\boldsymbol{x}_{\parallel,0} + R \boldsymbol{n}_\theta, \boldsymbol{x}_{\perp}) \bigr]
&\leq
K[\Phi_M].
\label{eq:app_KleqK}
\end{align}
Almost all directions in this set also satisfy Eq.~(\ref{eq:app_radial_Q_zero}).
If the inequality is strict for at least one of these directions, the corresponding configuration contradicts the minimality of $\Phi_M$, since it satisfies $Q = 0$ and lies outside $\mathcal{Z}_0$.

It remains to consider the case in which equality holds for every direction satisfying both Eqs.~(\ref{eq:app_radial_Q_zero}) and (\ref{eq:app_KleqK}).
Fix one such direction $\theta$ for which this equality holds and the inner integral in Eq.~(\ref{eq:app_int_Eabs}) vanishes.
Since $K \bigl[ \Phi_M(\boldsymbol{x}_{\parallel,0} + R \boldsymbol{n}_\theta, \boldsymbol{x}_{\perp}) \bigr] = K[\Phi_M] > 0$, we can choose $L > 0$ such that the annulus $L < R < 2L$ gives a positive contribution to $K$ for this configuration.
We stretch this configuration in the radial direction by taking
\begin{align}
\Phi_M(\boldsymbol{x}_{\parallel,0} + R'\boldsymbol{n}_\theta, \boldsymbol{x}_{\perp}),
\qquad
R'
&=
\begin{cases}
R, & 0 \le R \le L,
\\[2pt]
\sqrt{LR}, & L \le R \le 4 L,
\\[2pt]
R/2, & 4 L \le R.
\end{cases}
\label{eq:app_radial_stretching}
\end{align}
The original annulus $L < R' < 2L$ now extends over $L < R < 4L$.
Its width in logarithmic radius doubles, while the derivative of the field with respect to logarithmic radius is halved.
Since this derivative enters $K$ quadratically, the annulus gives half its original contribution.
The inner disk gives its original contribution, as does the outer region, where the constant radial rescaling cancels between the area element and the squared radial derivative.

For the chosen direction $\theta$, Eq.~(\ref{eq:app_int_Eabs}) gives $\Delta E_\perp \bigl[ \Phi_M(\boldsymbol{x}_{\parallel,0} + R \boldsymbol{n}_\theta, \boldsymbol{x}_{\perp}) \bigr] = 0$ at almost every radius.
The radial stretching in Eq.~(\ref{eq:app_radial_stretching}) preserves this property, and consequently the new configuration still satisfies $Q = 0$.
It obeys the same boundary conditions and lies outside $\mathcal{Z}_0$, since its value at $R = 0$ is still $\Phi_M(\boldsymbol{x}_{\parallel,0}, \boldsymbol{x}_{\perp})$.
Its $K$ is strictly smaller than $K[\Phi_M]$, again contradicting the minimality of $\Phi_M$.
This completes the proof by contradiction that the region in the $\boldsymbol{x}_{\parallel}$ plane where $\Delta E_\perp[\Phi_M(\boldsymbol{x}_{\parallel}, \boldsymbol{x}_{\perp})] \neq 0$ has nonzero area.

We then construct a variation along which $Q$ changes at first order.
Since the integral of this energy difference over the plane is $Q[\Phi_M] = 0$, the regions where $\Delta E_\perp > 0$ and where $\Delta E_\perp < 0$ must each have nonzero area.
We can therefore choose a weight $w(t, z)$ such that
\begin{align}
\int dt \, dz \, w(t, z) \, \Delta E_\perp \bigl[ \Phi_M(t, z, \boldsymbol{x}_{\perp}) \bigr]
&>
0.
\label{eq:app_weighted_energy_positive}
\end{align}
Here $w(t, z)$ is smooth, takes values between zero and one, and vanishes outside a bounded region of the $(t, z)$ plane.
For example, if $\Delta E_\perp > 0$ throughout a finite region, we may choose $w(t, z)$ to be a smooth function that is positive on a small part of that region and zero elsewhere.
Using this weight, we consider the following variation of $\Phi_M$,
\begin{align}
\Phi_v(t, z, \boldsymbol{x}_{\perp})
&=
\Phi_M\!\left( t - v \int_{-\infty}^t w(t', z) \, dt', \, z, \, \boldsymbol{x}_{\perp} \right),
\end{align}
where $v$ is a real parameter.
The first-order change in $Q$ along this variation is given by
\begin{align}
\left. \frac{dQ[\Phi_v]}{dv} \right|_{v=0}
&=
\int dt \, dz \, w(t, z) \,
\Delta E_\perp \bigl[ \Phi_M(t, z, \boldsymbol{x}_{\perp}) \bigr]
>
0.
\end{align}
Thus, it is shown that $Q$ varies at first order along this direction.

%%%%%%%%%%%%%%%%%%%%%%%%%%%%%%%%%%%%%%%%%%%%%%%%%%
\section{Sign of the Lagrange Multiplier}
\label{app:sign_mu}
%%%%%%%%%%%%%%%%%%%%%%%%%%%%%%%%%%%%%%%%%%%%%%%%%%

In this appendix, we show that the Lagrange multiplier $\mu$ associated with any non-background minimizer $\Phi_M$ of the modified reduced problem is positive.
We exclude $\mu = 0$ and $\mu < 0$ separately.

We first consider $\mu = 0$.
If $\mu = 0$, Eq.~(\ref{eq:eom_minimizer_CS}) reduces to
\begin{align}
\nabla_{\parallel}^2 \Phi_{A, M}
&=
0.
\end{align}
For each fixed $\boldsymbol{x}_{\perp}$, every component of
\begin{align}
\Phi_M(\boldsymbol{x}_{\parallel}, \boldsymbol{x}_{\perp}) - \Phi_{\mathrm{CS}}(\boldsymbol{x}_{\perp})
\end{align}
is therefore harmonic in the $\boldsymbol{x}_{\parallel}$ plane and approaches zero as $|\boldsymbol{x}_{\parallel}| \to \infty$.
The maximum principle then gives
\begin{align}
\Phi_M(\boldsymbol{x}_{\parallel}, \boldsymbol{x}_{\perp})
&=
\Phi_{\mathrm{CS}}(\boldsymbol{x}_{\perp}).
\end{align}
This would imply $\Phi_M = \Phi_{\mathrm{CS}} \in \mathcal{Z}_0$, in contradiction with the definition of the modified reduced problem.
Hence,
\begin{align}
\mu
&\neq
0.
\end{align}

We next consider $\mu < 0$.
In the following, we first use two localized short-wavelength perturbations in the transverse directions to construct a curve through $\Phi_M$ that satisfies $Q = 0$.
We then show that the second derivative of $K$ along this curve is negative at $\Phi_M$, contradicting the minimizing property of $\Phi_M$.

For an arbitrary variation $\phi$, we denote the first and second variations of $K$ by
\begin{align}
K_1[\phi]
&\equiv
\left. \frac{d}{d\epsilon} K[\Phi_M + \epsilon \phi] \right|_{\epsilon=0},
\qquad
K_2[\phi]
\equiv
\left. \frac{d^2}{d\epsilon^2} K[\Phi_M + \epsilon \phi] \right|_{\epsilon=0},
\end{align}
and define $Q_1[\phi]$ and $Q_2[\phi]$ in the same way.
The stationary condition in Eq.~(\ref{eq:stationary_CS}) gives
\begin{align}
K_1[\phi] + \mu Q_1[\phi]
&=
0.
\label{eq:app_stationary_variation}
\end{align}
The second variations are
\begin{align}
K_2[\phi]
&=
\int d^2x_{\parallel} \, d^2x_{\perp} \sum_A|\nabla_{\parallel} \phi_A|^2,
\\
Q_2[\phi]
&=
\int d^2x_{\parallel} \, d^2x_{\perp} \left[ \sum_A|\nabla_{\perp} \phi_A|^2 + \sum_{A, B} V_{AB}(\Phi_M)\phi_A \phi_B \right],
\label{eq:app_second_variations}
\end{align}
where
\begin{align}
V_{AB}(\Phi_M)
&\equiv
\left. \frac{\partial^2 V}{\partial \Phi_A \partial \Phi_B} \right|_{\Phi_M}.
\end{align}

We now introduce two localized short-wavelength perturbations in the transverse directions
\begin{align}
\phi_n^A(k; \boldsymbol{x}_{\parallel}, \boldsymbol{x}_{\perp})
&=
e^A f_n(\boldsymbol{x}_{\parallel}) \, g_n(\boldsymbol{x}_{\perp}) \cos \bigl( k \, \boldsymbol{n} \cdot \boldsymbol{x}_{\perp} + \alpha_n \bigr),
\qquad
n
=
a, b.
\label{eq:app_ripples}
\end{align}
Here, $n = a, b$ labels the two perturbations.
The vector $\boldsymbol{n}$ is a unit vector in the transverse subspace, $e^A$ specifies a direction in the field space, and $f_n$ and $g_n$ are smooth functions that vanish outside bounded regions.
We choose the two perturbations to be localized in separate, non-overlapping regions.

Since $K$ contains derivatives only in the $\boldsymbol{x}_{\parallel}$ directions, differentiating $\phi_n$ with respect to $\boldsymbol{x}_{\parallel}$ does not produce a factor of $k$.
Consequently,
\begin{align}
K_2[\phi_n]
&=
O(1)
\qquad
(k \to \infty).
\end{align}
By contrast, the transverse derivative in $Q_2$ gives
\begin{align}
\nabla_{\perp} \phi_n^A
&=
- k \, e^A f_n \, g_n \, \boldsymbol{n} \sin \bigl( k \, \boldsymbol{n} \cdot \boldsymbol{x}_{\perp} + \alpha_n \bigr) + O(1).
\end{align}
Since the potential term in Eq.~(\ref{eq:app_second_variations}) contains no transverse derivatives, the leading contribution to $Q_2$ comes from the first term in the right-hand side, which gives
\begin{align}
Q_2[\phi_n]
&=
c_n k^2 + O(k),
\qquad
c_n
>
0.
\end{align}
It follows that, if $\mu < 0$, sufficiently large $k$ gives
\begin{align}
K_2[\phi_n] + \mu Q_2[\phi_n]
&<
0.
\label{eq:app_negative_ripple}
\end{align}

It remains to impose $Q = 0$ throughout the deformation.
For this purpose, consider the two-parameter family
\begin{align}
\Phi(a, b)
&=
\Phi_M + a \, \phi_a + b \, \phi_b.
\end{align}
We choose $\phi_b$ such that $Q_1[\phi_b] \neq 0$, which is possible because $Q$ can be varied at first order at $\Phi_M$, as shown in Appendix~\ref{app:multiplier}.\footnote{
Since $Q_1$ is nonzero, the transverse equations of motion are not satisfied in some finite region.
We place the second perturbation there and choose a localized variation $\chi$ with $Q_1[\chi] \neq 0$ in the same region.
This region can be chosen away from the first perturbation and $\boldsymbol{x}_{\parallel,0}$ used below.
After fixing a sufficiently large $k$ we can add an arbitrarily small correction $\epsilon \chi$ to $\phi_b$ so that $Q_1[\phi_b] \neq 0$ while preserving Eq.~(\ref{eq:app_negative_ripple}).
We retain the notation $\phi_b$ for the corrected perturbation.
}
Then for every sufficiently small $a$ the second amplitude can be adjusted to a value $b = b(a)$ such that
\begin{align}
Q[\Phi(a, b(a))]
&=
0,
\qquad
b(0)
=
0.
\label{eq:app_constraint_curve}
\end{align}
Differentiating this relation at $a = 0$ gives
\begin{align}
b'(0)
&=
- \frac{Q_1[\phi_a]}{Q_1[\phi_b]}.
\end{align}
We define the first-order variation along the constrained curve at $a = 0$ by
\begin{align}
\phi_c
&\equiv
\left. \frac{d}{da} \Phi(a, b(a)) \right|_{a=0}
=
\phi_a
- \frac{Q_1[\phi_a]}{Q_1[\phi_b]} \phi_b.
\label{eq:constrained_curve}
\end{align}
The choice of $b'(0)$ ensures that this variation preserves $Q$ to first order
\begin{align}
Q_1[\phi_c]
&=
Q_1[\phi_a] - \frac{Q_1[\phi_a]}{Q_1[\phi_b]} Q_1[\phi_b]
=
0.
\end{align}
The stationary condition in Eq.~(\ref{eq:app_stationary_variation}) then gives
\begin{align}
K_1[\phi_c]
&=
0.
\end{align}

To determine whether $K$ increases or decreases along this family, we differentiate Eq.~(\ref{eq:app_constraint_curve}) once more.
This gives
\begin{align}
Q_2[\phi_c] + b''(0) Q_1[\phi_b]
&=
0,
\end{align}
and hence
\begin{align}
b''(0)
&=
- \frac{Q_2[\phi_c]}{Q_1[\phi_b]}.
\end{align}
Writing
\begin{align}
\mathcal{K}(a)
&\equiv
K[\Phi(a, b(a))],
\end{align}
its second derivative at $a = 0$ is
\begin{align}
\mathcal{K}''(0)
&=
K_2[\phi_c] + b''(0) K_1[\phi_b].
\end{align}
Equation~(\ref{eq:app_stationary_variation}) applied to $\phi_b$ gives
\begin{align}
K_1[\phi_b]
&=
- \mu Q_1[\phi_b].
\end{align}
We therefore obtain
\begin{align}
\mathcal{K}''(0)
&=
K_2[\phi_c] + \mu Q_2[\phi_c].
\label{eq:app_constrained_second_variation}
\end{align}

To determine the sign of $\mathcal{K}''(0)$, we substitute Eq.~(\ref{eq:constrained_curve}) into Eq.~(\ref{eq:app_constrained_second_variation}).
Because the two perturbations are localized in separate, non-overlapping regions, their cross terms vanish.
Equation~(\ref{eq:app_constrained_second_variation}) can thus be written as
\begin{align}
\mathcal{K}''(0)
&=
K_2[\phi_a] + \mu Q_2[\phi_a] + \left( \frac{Q_1[\phi_a]}{Q_1[\phi_b]} \right)^2 \left( K_2[\phi_b] + \mu Q_2[\phi_b] \right).
\end{align}
If $\mu < 0$, Eq.~(\ref{eq:app_negative_ripple}) shows that the first term is strictly negative and the second is nonpositive
for sufficiently large $k$.
Therefore we have
\begin{align}
\mathcal{K}''(0)
&<
0.
\end{align}
Together with $\mathcal{K}'(0) = K_1[\phi_c] = 0$, this gives
\begin{align}
K[\Phi(a, b(a))]
&<
K[\Phi_M],
\end{align}
for sufficiently small nonzero $a$.

The perturbations vanish outside bounded regions and therefore preserve the boundary conditions.
Moreover, since $\Phi_M \notin \mathcal{Z}_0$, there is a value $\boldsymbol{x}_{\parallel,0}$ at which the transverse configuration $\Phi_M(\boldsymbol{x}_{\parallel,0}, \boldsymbol{x}_{\perp})$ does not belong to $\mathcal{M}_0$.
We can choose $f_a$ and $f_b$ to vanish in a neighborhood of $\boldsymbol{x}_{\parallel,0}$, so that
\begin{align}
\Phi(a, b(a))(\boldsymbol{x}_{\parallel,0}, \boldsymbol{x}_{\perp})
&=
\Phi_M(\boldsymbol{x}_{\parallel,0}, \boldsymbol{x}_{\perp})
\notin
\mathcal{M}_0.
\end{align}
Thus, $\Phi(a, b(a)) \notin \mathcal{Z}_0$.
Equation~(\ref{eq:app_constraint_curve}) shows that it also satisfies $Q = 0$, and hence it is included in the modified reduced problem.
The inequality above therefore contradicts the minimizing property of $\Phi_M$.

We conclude that $\mu < 0$ is impossible.
Together with the exclusion of $\mu = 0$, this proves
\begin{align}
\mu
&>
0.
\end{align}
Physically, a negative $\mu$ would give the transverse-gradient contribution to the constrained second variation the wrong sign, producing an instability toward arbitrarily short-wavelength transverse perturbations.

%%%%%%%%%%%%%%%%%%%%%%%%%%%%%%%%%%%%%%%%%%%%%%%%%%
\bibliographystyle{JHEP}
\bibliography{main}
%%%%%%%%%%%%%%%%%%%%%%%%%%%%%%%%%%%%%%%%%%%%%%%%%%

%%%%%%%%%%%%%%%%%%%%%%%%%%%%%%%%%%%%%%%%%%%%%%%%%%
\end{document}